\documentclass[10pt,twocolumn,english,aps,prd,superscriptaddress,nofootinbib,preprintnumbers,showpacs,floatfix]{revtex4-2}
\usepackage{graphicx}
\usepackage{amsmath}
\usepackage{xcolor}
\usepackage[hidelinks]{hyperref}
\usepackage{orcidlink}

\newcommand{\Er}{\mathcal E_{\hat r\hat r}}
\newcommand{\Et}{\mathcal E_{\hat\theta\hat\theta}}
\newcommand{\Md}{M_{\mathrm{dyn}}}
\newcommand{\sbp}{\bar\sigma}
\newcommand{\ShadowRatio}{\mathcal R}
\newcommand{\rph}{r_{\mathrm{ph}}}

\begin{document}
\title{Optical Degeneracy and Tidal Effects of Black Holes Supported by a Nonminimally Coupled String Cloud}

\author{G. Alencar \orcidlink{0000-0002-3020-4501}}
\email{geova@fisica.ufc.br}
\affiliation{Departamento de F\'isica, Universidade Federal do Cear\'a, Caixa Postal 6030, Campus do Pici, 60455-760 Fortaleza, Cear\'a, Brazil.}

\author{R. N. Costa Filho \orcidlink{0000-0002-4654-8691}}
\email{rai@fisica.ufc.br}
\affiliation{Departamento de F\'isica, Universidade Federal do Cear\'a, Caixa Postal 6030, Campus do Pici, 60455-760 Fortaleza, Cear\'a, Brazil.}

\author{Francisco S. N. Lobo \orcidlink{0000-0002-9388-8373}}
\email{fslobo@ciencias.ulisboa.pt}
\affiliation{Instituto de Astrof\'{i}sica e Ci\^{e}ncias do Espa\c{c}o, Faculdade de Ci\^{e}ncias da Universidade de Lisboa, Edif\'{i}cio C8, Campo Grande, P-1749-016 Lisbon, Portugal}
\affiliation{Departamento de F\'{i}sica, Faculdade de Ci\^{e}ncias da Universidade de Lisboa, Edif\'{i}cio C8, Campo Grande, P-1749-016 Lisbon, Portugal}

\author{Micael S. Oliveira \orcidlink{0009-0009-2742-2311}}\email{micaeloliveira@fisica.ufc.br}
\affiliation{Departamento de F\'isica, Universidade Federal do Cear\'a, Caixa Postal 6030, Campus do Pici, 60455-760 Fortaleza, Cear\'a, Brazil.}

\author{Marcos V. de S. Silva \orcidlink{0000-0002-8080-9277}}
\email{marcos.vinicius@icen.ufpa.br}
\affiliation{Faculdade de F\'{\i}sica, Universidade Federal do Par\'{a}, Campus Universit\'{a}rio de Salin\'{o}polis, 68721-000, Salin\'opolis, Par\'{a}, Brazil.}

\date{\today}

\begin{abstract}
We study black holes supported by a cloud of strings with nonminimal worldsheet couplings to the curvature, using a previously derived background with two metric functions that reduces to the charged cloud of strings geometry on a single-function branch. The field equations make the photon-sphere condition, the critical impact parameter, the curvature invariants and the tidal tensor algebraic in one metric function. At fixed mass and string density there is a line in coupling space, the shadow-blind line, along which the asymptotically normalized critical impact parameter agrees with its Letelier value through second order. Along it the two spacetimes are conformally related at first order, so light rays coincide at that order. This degeneracy is lifted hierarchically, also where the null energy condition holds: the redshift, the thin-disk intensity at fixed impact parameter away from critical rays, the areal radii, the periapsis precession and the tidal tensor change at first order in the couplings, the ring widths, the angular Lyapunov exponent and the inner shadow at second order, and the critical impact parameter at third order. The angular shadow seen at a fixed finite areal radius changes at first order. For the examples studied the critical impact parameter changes by less than $4\times10^{-5}$, whereas the angular tidal component at the horizon differs by up to $66\%$ for infall from rest and $22\%$ for static observers near the horizon. We also find the couplings for which a horizon exists and for which the radial tidal force changes sign outside it, and reduce the Jacobi fields for infall from rest to quadratures. Under the adopted mass and distance prescriptions, the shadow size of Sagittarius A* selects a band around the shadow-blind line, while an estimate from the precession of S2 constrains a different parameter combination if the cloud extends to its orbit.
\end{abstract}
\maketitle

\section{Introduction}

Gravitational waves from compact binary mergers~\cite{LIGOScientific:2016aoc,LIGOScientific:2017vwq} and the imaging of the environments of M87* and Sagittarius A* by the Event Horizon Telescope~\cite{EventHorizonTelescope:2019dse,EventHorizonTelescope:2022wkp} have strengthened the connection between black hole geometry and observable phenomena. These developments motivate the investigation of matter-supported black holes and of the physical effects of departures from the Schwarzschild geometry. More generally, complementary probes of gravity provide a way to assess how different physical mechanisms affect the strong-field region~\cite{Addazi:2021xuf}. In a static spherical spacetime, photon capture probes the optical potential, while the relative acceleration of freely falling particles probes the curvature in the observer's frame. The shadow and the tidal field therefore provide distinct geometric diagnostics of the same background.

A useful model of an extended source is the cloud of strings introduced by Letelier~\cite{Letelier:1979ej} and developed in the string-dust description of Stachel~\cite{Stachel:1980zr}. In spherical symmetry, radial Nambu--Goto strings produce a source with $p_r=-\rho$ and vanishing tangential pressure. The corresponding black hole has a solid angle deficit, with metric function $f(r)=1-a-2M/r$. The same exterior metric form occurs for a global monopole~\cite{Barriola:1989hx}, illustrating that the geometry alone does not uniquely determine the matter realization. Backgrounds with a cloud of strings have been investigated in accretion, deformations of general relativity and higher-curvature gravity~\cite{Ganguly:2014cqa,Panotopoulos:2018law,MoraisGraca:2017geu,Singh:2020nwo,Ghosh:2014dqa,deMToledo:2018tjq}, as well as in optical and thermodynamic studies~\cite{Mustafa:2022xod,Kumar:2025mpb,Kumar:2025kzt,Ahmed:2025qza}. String fluids provide a broader setting in which transverse stresses can be included~\cite{Letelier:1983du,Soleng:1993yr,Kopczynski:1987wb,Schubring:2014ena,Santos:2025fluid}.

The Letelier--Alencar construction~\cite{Alencar:2025zyl} generalizes the original source by allowing an additional magnetic-like component of the bivector current. Its static stress tensor satisfies $p_r=-\rho$ and has positive tangential pressure. The tidal and optical properties of this geometry have already been considered~\cite{Silva:2025hwl,Silva:2026opt}, alongside extensions involving charged configurations, regularization and other matter components~\cite{Muniz:2025reg,EslamPanah:2026u1,EslamPanah:2026cjx,Ahmed:2025nfi}. These studies motivate a complementary question: how do the shadow and tidal response change when transverse stresses originate from explicit curvature couplings in the action of the strings?

A companion work~\cite{Alencar:2026gue} addresses the interpretation of the Letelier--Alencar source and constructs a cloud of bosonic strings with nonminimal worldsheet couplings to the Ricci scalar, the Ricci tensor and the Riemann tensor. The source is obtained by varying the action, and radial worldsheets remain exact solutions of their own embedding equations. The resulting Einstein equations admit a family with two metric functions expressed through exponentials and error functions. A particular relation between the couplings yields a single-function branch whose metric coincides with that of a charged black hole surrounded by a Letelier cloud~\cite{Toledo:2018hav}. In the present model, however, the inverse-square term originates from the curvature couplings of the strings. The general branch has a nonconstant lapse and distinct temporal and radial metric potentials, giving an additional geometric dependence to be examined.

Tidal effects likewise probe the local structure of the geometry. They describe the relative acceleration of neighboring geodesics and hence the deformation of an extended body~\cite{10.1093/oso/9780198862024.001.0001,hobson2006}. In the Schwarzschild spacetime a freely falling body is stretched in the radial direction and compressed in the angular directions, with amplitudes that grow toward the center~\cite{hobson2006}. Near supermassive black holes these forces can disrupt stars whose orbits penetrate the tidal radius, provided that this radius lies outside the horizon, which depends on the mass of the black hole and on the structure of the star~\cite{Rees:1988bf,Gezari:2021bmb}; the process has recently been analyzed through the Roche limit in regular and charged geometries~\cite{Silva:2026roche,Junior:2026upy}. The tidal response depends on the timelike trajectory and on the orthonormal frame used to describe geodesic deviation: radial infall in a parallel-transported frame is the usual setting~\cite{Crispino2016Tidal,LimaJunior2022Tidal}, circular orbits have been treated in Fermi normal coordinates~\cite{Ishii:2005xq}, and static observers describe the tidal field in the frame of a body held at rest~\cite{Silva:2026roche}.

Charged and matter-supported black holes provide examples in which stretching and compression differ from the Schwarzschild behavior. In the Reissner--Nordstr\"om spacetime and in other charged geometries the radial and angular components change sign at certain radii~\cite{Crispino2016Tidal,Lima:2020wcb,Junior:2026upy}. Similar transitions occur when the black hole is surrounded by matter, as in Kiselev~\cite{Shahzad:2017vwi} and dirty black hole~\cite{LimaJunior2022Tidal} spacetimes, and in regular and black-bounce geometries, where the tidal forces can also remain finite in the central region~\cite{Sharif:2018gaj,Lima:2020wcb,Arora:2023ltv,Crispim:2025cql,Alencar:2026dmm}. For string clouds, tidal forces have been obtained for a Schwarzschild black hole surrounded by a cloud of strings and quintessence~\cite{Uniyal:2022ouc} and for the Letelier--Alencar geometry, in which radial infall can reverse the stretching and compression regimes~\cite{Silva:2025hwl}. These considerations are particularly relevant here because the single-function and general branches have different lapse structures: with a nonconstant lapse the angular components of the tidal tensor depend on the energy of radially moving observers, so the choice of observer becomes part of the result.

In this work we investigate the geodesics, the shadow, the optical appearance of a thin accretion disk and the tidal response of these black holes, focusing on their dependence on the string density and on the curvature couplings. A central question is whether distinct geometries, obtained with different combinations of the couplings, can have nearly identical optical observables, and which properties remain sensitive to the couplings when they do. This is a version of the inverse problem of determining how much of the geometry can be recovered from a limited set of observables. Nonisometric black holes can cast the same shadow, although their lensing is generically different~\cite{LimaJunior:2021sameshadow}. Here we use the exact solutions of the companion work to identify a direction in coupling space, at fixed mass and string density, along which the asymptotically normalized critical impact parameter agrees with Letelier through second order. A first-order conformal relation accounts for the matching of null paths and of the corresponding ring observables at that order. The second-order cancellation in the capture scale is an additional property of this family. We follow the breaking of this degeneracy across the ring observables, redshifts, timelike dynamics and tidal measurements. The tidal tensor, in particular its angular component near the horizon measured by infalling observers, turns out to be much more sensitive to the couplings than the optical observables. Because the asymptotic region is conical, the critical impact parameter of a photon orbit must be distinguished from the angular radius measured by a specified observer~\cite{PerlickTsupko2022}, and the mass entering the comparison with observations has to be identified. The analysis concerns test photons and freely falling neutral test bodies. The background geometry determines their motion, while perturbations of the matter sources depend on the underlying matter dynamics.

The paper is organized as follows. Section~\ref{sec:model} presents the string cloud and its field equations, and Sec.~\ref{sec:solutions} the black hole solutions, their horizon structure and the parameters used throughout. Section~\ref{sec:geodesics} discusses null and timelike geodesics and fixes the normalization of energies, impact parameters and mass. The shadow, the comparison with the EHT results and the optical appearance of a thin accretion disk are the subject of Sec.~\ref{sec:shadow}, and the tidal tensor measured by radially infalling, static and circular observers, together with the Jacobi fields for infall from rest, that of Sec.~\ref{sec:tidal}. In Sec.~\ref{sec:blind} we compare black holes whose asymptotic capture scale agrees with that of Letelier through second order in the couplings, and Sec.~\ref{sec:conclusions} contains our conclusions. Appendix~\ref{app:weak} gives the weak-coupling expansions.

We use the signature $(-,+,+,+)$ and units $G=c=1$. Our curvature convention is $[\nabla_\mu,\nabla_\nu]v^\alpha=R^\alpha{}_{\beta\mu\nu}v^\beta$.

\section{The nonminimally coupled string cloud}
\label{sec:model}

\subsection{Worldsheet action}
\label{sec:action}

The model couples Einstein gravity to a collection of bosonic strings with action
\begin{eqnarray}
&& S =\frac{1}{16\pi}\int d^4x\sqrt{-g}\,R\nonumber\\
&& -\mu\sum_i\int_{\Sigma_i}d^2\xi\sqrt{-\gamma_i}\left[1+\lambda_1R+\lambda_2\mathcal I_{2,i}+\lambda_3\mathcal I_{3,i}\right],
 \label{eq:action}
\end{eqnarray}
where $\mu>0$ is the string tension and
\begin{equation}
 \mathcal I_{2,i}=R_{\mu\nu}P_i^{\mu\nu},\qquad \mathcal I_{3,i}=R_{\mu\nu\rho\sigma}P_i^{\mu\rho}P_i^{\nu\sigma}.
\end{equation}
Here $\gamma_{i,AB}=g_{\mu\nu}\partial_A X_i^\mu\partial_B X_i^\nu$ is the induced metric and $P_i^{\mu\nu}=\gamma_i^{AB}\partial_A X_i^\mu\partial_B X_i^\nu$ is the tangential projector. The constants $\lambda_i$ have dimensions of length squared. The use of geometric terms in worldsheet effective actions has precedents in the description of cosmic strings~\cite{Gregory:1988qv,Anderson:1997ip}. General methods for their variation are developed in Refs.~\cite{Capovilla:1994bs,Carter:1997pb,Fonda:2016ine,Armas:2017pvj}.

\subsection{Radial strings and stress-energy tensor}
\label{sec:source}

For radial worldsheets $X_i^\mu=(t,r,\theta_i,\phi_i)$ uniformly distributed over the angles, the bare string density is $\rho_{\rm str}=a/(8\pi r^2)$. We write
\begin{equation}
 ds^2=-A(r)dt^2+\frac{dr^2}{F(r)}+r^2d\Omega^2,\quad A(r)=N^2(r)F(r),
 \label{eq:metric}
\end{equation}
and introduce
\begin{equation}
 s=a(3\lambda_1+\lambda_2).
 \label{eq:s}
\end{equation}
The radial sheets are totally geodesic for arbitrary $N$ and $F$. The contracted Gauss identity reduces $\mathcal I_3$ to the intrinsic scalar curvature of each sheet; its linear contribution to the bulk field equations vanishes in two dimensions. Thus $\lambda_3$ does not enter $A$ or $F$ and cannot be constrained by the shadow or by geodesic tidal effects, although it contributes to the Wald entropy (Sec.~\ref{sec:invariants}).

For clarity, denote the geometrically normalized source by $\mathcal T^\mu{}_{\nu}=8\pi T^\mu{}_{\nu}$. Its nonzero components are~\cite{Alencar:2026gue}
\begin{align}
 \mathcal T^t{}_t&=-\frac{a}{r^2}+\frac{2(sF-a\lambda_1)}{r^4},\\
 \mathcal T^r{}_r&=-\frac{a}{r^2}-\frac{2(sF+a\lambda_1)}{r^4},\\
 \mathcal T^\theta{}_\theta=\mathcal T^\phi{}_\phi&=\frac{2a\lambda_1}{r^4}-\frac{2s}{r^4}\left(rF'+rF\frac{N'}N-F\right).
 \label{eq:source}
\end{align}
This source follows from varying the action~\eqref{eq:action} with respect to $g_{\mu\nu}$ at fixed embeddings. The embedding equations of the radial sheets are identically satisfied for arbitrary $N$ and $F$, so that $\nabla_\mu T^{\mu\nu}=0$ holds without using the Einstein equations; the derivation is given in Ref.~\cite{Alencar:2026gue}.

\subsection{Field equations and energy conditions}
\label{sec:energy}

The field equations reduce to
\begin{equation}
 \frac{N'}N=-\frac{2s}{r^3},\qquad rF'+\left(1-\frac{2s}{r^2}\right)F=1-a-\frac{2a\lambda_1}{r^2}.
 \label{eq:background_equations}
\end{equation}
The effective energy density and pressures are $\rho_{\rm eff}=-T^t{}_t$, $p_r=T^r{}_r$ and $p_\perp=T^\theta{}_\theta$, the eigenvalues of $T^\mu{}_\nu$ in the static region $F>0$. The bare density $\rho_{\rm str}$ and $\rho_{\rm eff}$ should not be identified when the curvature couplings are nonzero. Eliminating $F'$ and $N'$ with Eq.~\eqref{eq:background_equations} and writing $h(r)\equiv1-a-2a\lambda_1/r^2$ for the right-hand side of the equation for $F$, Eq.~\eqref{eq:source} gives
\begin{align}
 8\pi(\rho_{\rm eff}+p_r)&=-\frac{4sF}{r^4},\\
 8\pi(\rho_{\rm eff}-p_r)&=\frac{2a}{r^2}+\frac{4a\lambda_1}{r^4},\\
 8\pi(\rho_{\rm eff}+p_\perp)&=\frac{a}{r^2}+\frac{4a\lambda_1-2s(h-F)}{r^4},\\
 8\pi(\rho_{\rm eff}-p_\perp)&=\frac{a}{r^2}+\frac{2s(h-3F)}{r^4},\\
 8\pi(\rho_{\rm eff}+p_r+2p_\perp)&=\frac{4[a\lambda_1-s(h-F)]}{r^4}.
 \label{eq:energy-conditions}
\end{align}
The combination $\rho_{\rm eff}-p_r$ does not depend on $s$, and the term $a/r^2$ of the Letelier cloud cancels from the last line. The classification below refers to the exterior of the black holes. For $F<0$ the radial direction becomes timelike, and the corresponding identifications are $\rho_{\rm eff}=-T^r{}_r$ and $p_r=T^t{}_t$; the radial null contraction below remains valid on either side of the horizon.

For radial null vectors $8\pi T_{\mu\nu}k^\mu k^\nu=-4s(k^r)^2/r^4$ on either side of the horizon~\cite{Alencar:2026gue}, so the radial null energy condition is violated for $s>0$, saturated for $s=0$ and satisfied for $s<0$. The condition $s=0$ therefore identifies the single-function branch. For $s>0$, which includes the half of the shadow-blind line studied in Sec.~\ref{sec:blind}, the null, weak, strong and dominant conditions all fail. These statements refer to the metric $g_{\mu\nu}$: to first order in the couplings, the source written in the metric obtained by the field redefinition of Ref.~\cite{Alencar:2026gue} saturates the radial null condition for both signs of $s$, so the energy conditions of the effective source depend on the choice of metric variables.

For $s=0$ all the energy conditions hold if and only if $\lambda_1\geq0$ (Sec.~\ref{sec:single}). For $s<0$, Eq.~\eqref{eq:background_equations} gives, with $D\equiv h-F$,
\begin{equation}
 (rND)'=\frac{2N}{r^2}\left(2a\lambda_1-sh\right).
 \label{eq:h-F}
\end{equation}
At the event horizon $rND\geq0$, and $rND\to2M$ at infinity. Since $h$ is positive in the exterior for $\lambda_1\geq0$ and decreases with $r$ for $\lambda_1<0$, the right-hand side of Eq.~\eqref{eq:h-F} either is positive or changes sign once, from positive to negative. Thus $rND$ has no interior minimum, and $D>0$ for $r>r_+$. Equation~\eqref{eq:energy-conditions} then shows that for $s<0$ and $\lambda_1\geq0$ the null, weak and strong conditions hold in the whole exterior.

The dominant condition also requires $\rho_{\rm eff}\geq|p_\perp|$. For $s<0$ and $\lambda_1\geq0$ it can fail only through $p_\perp>\rho_{\rm eff}$, which requires $F<h/3$ and therefore excludes large radii; near the horizon this happens when $ar_+^2<2|s|h(r_+)$. For $a=0.1$ it fails somewhere in the exterior for $0\leq\kappa<0.829$, in a band that starts at, or just above, the boundary of the black hole domain and ends at $\sbp$ between $-0.21$ and $-0.17$. As $a\to0$ at fixed $(\kappa,\sbp)$ it fails near the horizon for every nonextremal black hole with $s<0$. For $\lambda_1<0$ the strong condition fails at large $r$, and the tangential null condition fails for $r^2\lesssim-4\lambda_1$.

The other half of the shadow-blind line, $\lambda_1<0$ and $s<0$, contains black holes for $-9/\pi<\sbp<0$, where it lies inside the region~\eqref{eq:lobe}. There the radial null condition holds, and the strong condition holds near the horizon but fails at large $r$. The weak condition holds in the whole exterior if and only if the null one does and $r_+^2\geq-2\lambda_1$; the dominant one requires, in addition, $ar_+^2\geq2|s|h(r_+)$, without which $p_\perp>\rho_{\rm eff}$ near the horizon. For $a=0.1$ the null condition holds along this half, the weak condition for $\sbp\gtrsim-0.60$ and the dominant one for $\sbp\gtrsim-0.21$. For $a\ll1$ at fixed $\sbp$, $-4\lambda_1$ grows and the tangential null condition fails in a region whose radial extent grows as $a^{-1/2}$. Apart from the Letelier point, no black hole on the shadow-blind line satisfies all the energy conditions in the whole exterior.
\section{Black hole solutions}
\label{sec:solutions}

\subsection{Parameters and scaling with the dynamical mass}
\label{sec:parameters}

The solutions below contain an integration constant $M$, the mass parameter of the metric. For $M>0$, introduce
\begin{equation}
 \alpha=\frac{\lambda_1}{M^2},\qquad \sigma=\frac{s}{M^2}=a\frac{3\lambda_1+\lambda_2}{M^2}.
 \label{eq:parameters}
\end{equation}
At fixed $M$, the background is specified by $(a,\alpha,\sigma)$, and for $a>0$ the original coupling is recovered as $\lambda_2/M^2=\sigma/a-3\alpha$. The principal domain is $0<a<1$, which admits an asymptotic static region with a solid angle deficit. Schwarzschild is recovered when $a\to0$ at fixed finite curvature couplings; $s$ then also vanishes. Taking $a\to0$ with $s$ held nonzero is a different, singular scaling of the couplings. The Letelier limit sets $\lambda_1=\lambda_2=0$, while the single-function sector has $\sigma=0$ and can retain nonzero $\alpha$. The sectors $\sigma>0$ and $\sigma<0$ must be studied separately.

Comparisons across different values of $a$ are made in units of the dynamical mass $\Md=M/(1-a)$, Eq.~\eqref{eq:dynmass}, which is the mass measured by distant Keplerian orbits (Sec.~\ref{sec:kepler}). Dividing Eq.~\eqref{eq:background_equations} by $1-a$ shows that $F/(1-a)$ and $A/(1-a)$, written in units of $\Md$, depend on the parameters only through
\begin{align}
 \kappa&\equiv2a(1-a)\alpha=\frac{2a\lambda_1}{(1-a)\Md^2},\\
 \sbp&\equiv(1-a)^2\sigma=\frac{s}{\Md^2}.
 \label{eq:kappa}
\end{align}
Consequently, the horizon and photon-sphere radii in units of $\Md$, the shadow ratio of Sec.~\ref{sec:eht} and the sign of the radial tidal component depend only on $(\kappa,\sbp)$. The Letelier family is $\kappa=\sbp=0$ for every $a$, and the single-function branch is $\sbp=0$. The values $a=0.1$ and $0.3$ used in the tables and figures are illustrative; orbital data require $a\ll1$ in the Letelier limit (Sec.~\ref{sec:precession}), but $\kappa$ and $\sbp$ can remain of order unity for small $a$ because they involve the products $a\lambda_1$ and $a\lambda_2$.

\subsection{The single-function branch}
\label{sec:single}

For $s=0$ and $a>0$, one has $\lambda_2=-3\lambda_1$. Normalizing $N$ to unity gives
\begin{equation}
 \begin{aligned}
 A(r)=F(r)=f(r)&=1-a-\frac{2M}{r}+\frac{Q_{\rm eff}^2}{r^2},\\
 Q_{\rm eff}^2&\equiv2a\lambda_1.
 \end{aligned}
 \label{eq:single}
\end{equation}
The notation $Q_{\rm eff}^2$ is useful in the $\lambda_1\geq0$ sector and does not introduce a gauge charge. The source is
\begin{equation}
 8\pi\rho_{\rm eff}=-8\pi p_r=\frac a{r^2}+\frac{2a\lambda_1}{r^4},\qquad 8\pi p_\perp=\frac{2a\lambda_1}{r^4}.
\end{equation}
For $a>0$ and $\lambda_1>0$ this source satisfies the usual null, weak, dominant and strong energy conditions. The metric coincides with the charged cloud of strings geometry~\cite{Toledo:2018hav}, so test-particle and photon observables at matched metric parameters coincide as well: a shadow or a geodesic tidal measurement alone cannot distinguish the matter origin of this branch.

For $0<a<1$, $M>0$ and $\lambda_1>0$, horizons exist when $M^2\geq2a(1-a)\lambda_1$, with
\begin{equation}
 r_\pm=\frac{M\pm\sqrt{M^2-2a(1-a)\lambda_1}}{1-a}.
 \label{eq:horizons_single}
\end{equation}
Equality defines an extremal black hole. For $\lambda_1=0$, the positive horizon is $r_+=2M/(1-a)$ and the metric reduces to Letelier. For $\lambda_1<0$, it is preferable to retain $2a\lambda_1$ explicitly rather than use the charge notation: there is one positive horizon for $M>0$ and $0<a<1$. This sector has negative tangential pressure and should be distinguished from the positive-coupling branch.

\subsection{The general two-function branch}
\label{sec:general}

For $s\neq0$, integration of Eq.~\eqref{eq:background_equations} gives
\begin{align}
 N(r)&=e^{s/r^2},\nonumber\\
 F(r)&=1-a+\frac{e^{-s/r^2}}r\left[-2M+\mathcal C\operatorname{erfi}\!\left(\frac{\sqrt s}r\right)\right],
 \label{eq:F}\\
 \mathcal C&=\sqrt\pi\left[\frac{a\lambda_1}{\sqrt s}-(1-a)\sqrt s\right].\nonumber
\end{align}
The integration constant $M$ is the mass parameter in the metric, with the coordinate time fixed by $N\to1$ at infinity. The imaginary error function is
\begin{equation}
 \operatorname{erfi}(z)=\frac2{\sqrt\pi}\int_0^z e^{u^2}\,du.
\end{equation}
For $s>0$, Eq.~\eqref{eq:F} is explicitly real. For $s<0$ it takes the real form
\begin{eqnarray}
 F(r) &=& 1-a+\frac{e^{|s|/r^2}}r\Bigg[-2M\nonumber\\
 && \hspace{-0.75cm} +\sqrt\pi\left(\frac{a\lambda_1}{\sqrt{|s|}}+(1-a)\sqrt{|s|}\right)\operatorname{erf}\!\left(\frac{\sqrt{|s|}}r\right)\Bigg].
 \label{eq:negative}
\end{eqnarray}
Both representations tend continuously to Eq.~\eqref{eq:single} as $s\to0$. Related exponential and error-function radial structures occur in planar axionic Horndeski solutions~\cite{Baggioli:2021ejg}, whose matter action and transverse geometry differ from those considered here.

\begin{figure}
\includegraphics[width=1.\columnwidth]{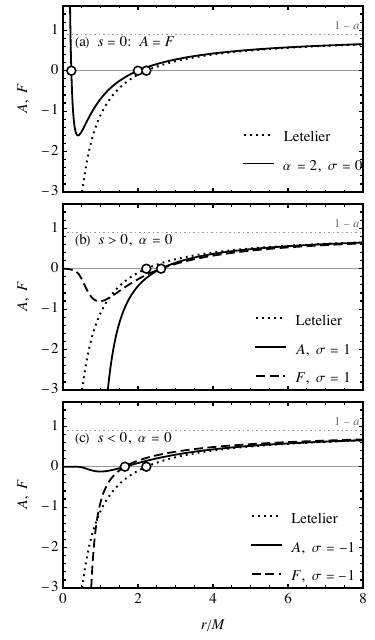}
\caption{Metric functions for $a=0.1$, with the Letelier black hole (dotted) as reference. (a) Single-function branch with $\alpha=2$, for which $A=F$. (b) and (c) General branch with $\alpha=0$ and $\sigma=1$ and $\sigma=-1$, respectively; solid and dashed curves show $A$ and $F$. The thin dotted line marks the asymptotic value $1-a$, and open circles mark the horizons.}
\label{fig:metric}
\end{figure}

A representation which is real for either sign of $s$ and continuous at $s=0$ follows directly from the integrating factor $re^{s/r^2}$:
\begin{eqnarray}
 F(r)&=&\frac{e^{-s/r^2}}{r}\big[(1-a)r-2M-I(r)\big],\\
 I(r)&=&\int_r^\infty du\left[e^{s/u^2}\left(1-a-\frac{2a\lambda_1}{u^2}\right)-(1-a)\right].
 \label{eq:integral}
\end{eqnarray}
This form is also useful for controlling the cancellation of terms near the single-function limit. At large radius,
\begin{eqnarray}
 A(r)&=& 1-a-\frac{2M}r+\frac{2a\lambda_1}{r^2}+O(r^{-3}),\\
 F(r)&=& 1-a-\frac{2M}r+\frac{2[a\lambda_1-(1-a)s]}{r^2}+O(r^{-3}).
 \label{eq:asymptotics}
\end{eqnarray}
Thus $s$ affects the two potentials differently: it cancels from the inverse-square coefficient of $A$ but not from that of $F$. The full functions, rather than this asymptotic truncation, are needed near photon orbits and horizons. They are compared in Fig.~\ref{fig:metric}: $A$ and $F$ share the horizon and the asymptotic value $1-a$ but differ in between, since $A/F=N^2=e^{2s/r^2}$. For $\lambda_1=0$ and $s>0$, $A>F$ outside the horizon, while $F\to0^-$ and $A\to-\infty$ at the center. For $\lambda_1=0$ and $s<0$ the roles are exchanged whenever a horizon exists ($\sigma>\sigma_{\min}$, Sec.~\ref{sec:horizons}): $A<F$ outside the horizon, while $F\to-\infty$ and $A\to0^-$ at the center.

\subsection{Horizon structure and black hole domain}
\label{sec:horizons}

An outer horizon is a positive root $r_+$ of $F$, with a connected static exterior $F(r)>0$ for $r>r_+$. Since $N$ is finite and positive at every finite $r>0$, the positive zeros of $A$ and $F$ coincide. The horizon equation can be written as
\begin{equation}
 2M=(1-a)r_+e^{s/r_+^2}+\mathcal C\operatorname{erfi}\!\left(\frac{\sqrt s}{r_+}\right),
 \label{eq:horizon}
\end{equation}
with its real continuation understood when $s<0$. Its roots are those of
\begin{equation}
 H(r)\equiv re^{s/r^2}F(r),\qquad H'(r)=e^{s/r^2}h(r),
 \label{eq:H}
\end{equation}
where $h(r)\equiv1-a-2a\lambda_1/r^2$ is the right-hand side of the equation for $F$ in Eq.~\eqref{eq:background_equations}. By Eq.~\eqref{eq:integral}, $H=(1-a)r-2M-I(r)$, and Eq.~\eqref{eq:horizon} reads $H(r_+)=0$. At a root, Eq.~\eqref{eq:background_equations} gives
\begin{equation}
 F'(r_+)=\frac{1-a}{r_+}-\frac{2a\lambda_1}{r_+^3},
 \label{eq:horizon_derivative}
\end{equation}
so a degenerate horizon requires
\begin{equation}
 r_{\rm e}^2=\frac{2a\lambda_1}{1-a}=\kappa\Md^2.
 \label{eq:extremal_radius}
\end{equation}
For $0<a<1$ this requires $\lambda_1>0$. Differentiating Eq.~\eqref{eq:background_equations} and setting $F=F'=0$ gives $F''(r_{\rm e})=4a\lambda_1/r_{\rm e}^4=2(1-a)/r_{\rm e}^2>0$, so a degenerate horizon is a double root at which $F$ has a minimum. The corresponding mass follows from Eq.~\eqref{eq:horizon} and depends on $s$; the discriminant in Eq.~\eqref{eq:horizons_single} applies only to $s=0$.

Since $H'$ has the sign of $h$, $H$ increases for $\lambda_1\leq0$, while for $\lambda_1>0$ it decreases for $r<r_{\rm e}$ and increases for $r>r_{\rm e}$. There is therefore at most one horizon for $\lambda_1\leq0$, and for $\lambda_1>0$ at most an event horizon $r_+>r_{\rm e}$ and an inner horizon $r_-<r_{\rm e}$. Since $H\to+\infty$ as $r\to\infty$, their existence is decided by the limit of $H$ at the center. For $s\geq0$, $H(0^+)=+\infty$ for $\lambda_1>0$ and $H(0^+)<0$ for $\lambda_1\leq0$; for $s>0$ and $\lambda_1\neq0$, $F$ tends to the finite value $a\lambda_1/s$ at the center. For $s<0$, Eq.~\eqref{eq:negative} gives $H(0^+)=K$, with $F\simeq e^{|s|/r^2}K/r$ when $K\neq0$, where
\begin{equation}
 K=\sqrt\pi\left[\frac{a\lambda_1}{\sqrt{|s|}}+(1-a)\sqrt{|s|}\right]-2M.
 \label{eq:K}
\end{equation}
In terms of the mass, $K=2(M_0-M)$, where $M_0$ is the mass for which $F$ has a finite limit at the center; the classification below agrees with the one obtained in Ref.~\cite{Alencar:2026gue} by varying $M$ at fixed couplings. In the variables~\eqref{eq:kappa}, $K<0$ reads
\begin{align}
 &\kappa<\frac{4}{\sqrt\pi}\sqrt{|\sbp|}-2|\sbp|,\qquad \sbp<0,\nonumber\\
 &\text{i.e.,}\quad y_-<\sqrt{|\sbp|}<y_+,\qquad y_\pm\equiv\frac{1}{\sqrt\pi}\pm\sqrt{\frac1\pi-\frac\kappa2}.
 \label{eq:lobe}
\end{align}
This region exists only for $\kappa<2/\pi$, and for $\kappa\leq0$, where $y_-\leq0$, only the upper bound is active.

For $\lambda_1\leq0$ a horizon exists if and only if $H(0^+)<0$: for every $s>0$, for $s=0$ (with $M>0$ when $\lambda_1=0$) and, for $s<0$, inside the region~\eqref{eq:lobe}, i.e., for $\sbp>-y_+^2$. Otherwise $F>0$ for all $r>0$ and the central singularity is naked. For $\lambda_1=0$ this gives
\begin{equation}
 \sigma>\sigma_{\min}=-\frac{4}{\pi(1-a)^2},\quad\text{i.e.,}\quad\sbp>-\frac4\pi,
 \label{eq:sigma-min}
\end{equation}
and the horizon radius tends to zero as $\sigma\to\sigma_{\min}$ from above.

For $\lambda_1>0$ horizons exist if and only if $H(r_{\rm e})\leq0$, the equality giving the degenerate horizon. For $H(r_{\rm e})<0$ the event horizon always exists, and the inner horizon exists if and only if $H(0^+)>0$. Every nonextremal black hole with $s\geq0$ therefore has two horizons, including those on the line~\eqref{eq:blind} studied in Sec.~\ref{sec:blind}. For $s<0$ a nonextremal black hole has two horizons if $K>0$, whereas for $K<0$ the inner horizon has reached the singularity and only $r_+$ remains. Since $H$ decreases on $(0,r_{\rm e})$, $K<0$ implies $H(r_{\rm e})<0$, so the region~\eqref{eq:lobe} lies inside the black hole domain. In the range examined, this domain is bounded from below by the curve $\sbp_{\mathrm{ext}}(\kappa)$ of degenerate horizons, $H(r_{\rm e})=0$. It runs from the limiting point $\sbp=-4/\pi$ at $\kappa=0$ to $\sbp=0$ at $\kappa=1$, the extremal single-function black hole, and extends to $\kappa>1$ with $\sbp>0$.

\begin{figure}
\includegraphics[width=\columnwidth]{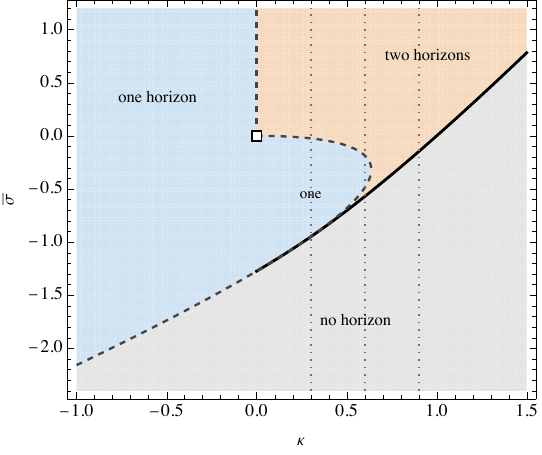}
\caption{Number of horizons in the $(\kappa,\sbp)$ plane, Eq.~\eqref{eq:kappa}. The solid curve is the degenerate horizon $\sbp_{\mathrm{ext}}(\kappa)$, $H(r_{\rm e})=0$. On the dashed curves a horizon reaches $r=0$: $K=0$, Eq.~\eqref{eq:lobe}, for $\sbp<0$, and $\kappa=0$ for $\sbp>0$. The open square marks the Letelier black hole and the dotted lines the values of $\kappa$ in Fig.~\ref{fig:horizons}.}
\label{fig:domain}
\end{figure}

On the curve $K=0$ the exponential term of Eq.~\eqref{eq:negative} is absent and, as for $s>0$, $F$ is finite at the center,
\begin{equation}
 F(r)=-\frac{a\lambda_1}{|s|}+\frac{a\lambda_1+(1-a)|s|}{2|s|^2}\,r^2+O(r^4).
 \label{eq:F-K0}
\end{equation}
Then $H(0^+)=0$: for $\lambda_1>0$ the inner horizon has shrunk to $r=0$ and only $r_+$ remains, while for $\lambda_1\leq0$ there is no horizon. For $\lambda_1=0$ this curve is $\sigma=\sigma_{\min}$. Its two branches meet at $\kappa=2/\pi$, $\sbp=-1/\pi$. Figure~\ref{fig:domain} summarizes the classification in the $(\kappa,\sbp)$ plane.

\begin{figure}
\includegraphics[width=\columnwidth]{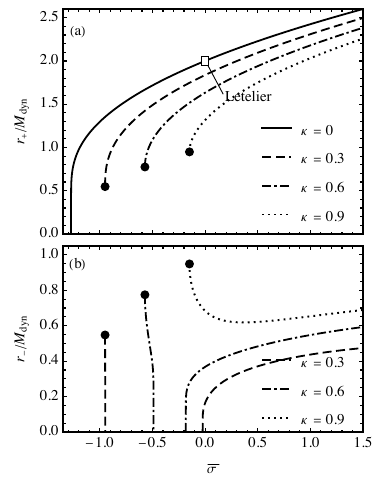}
\caption{Radii of the event horizon (a) and of the inner horizon (b) in units of $\Md$, as functions of $\sbp$ for fixed $\kappa$, Eq.~\eqref{eq:kappa}. Filled circles mark degenerate horizons, where $r_+=r_-=\sqrt\kappa\,\Md$, and the open square marks the Letelier black hole. For $\kappa=0.3$ and $0.6$ the inner horizon is absent in the interval of Eq.~\eqref{eq:lobe} and reaches $r=0$ at its edges.}
\label{fig:horizons}
\end{figure}

Figure~\ref{fig:horizons} shows the horizon radii as functions of $\sbp$ along $\kappa=0$ and the dotted lines of Fig.~\ref{fig:domain}. The event horizon grows with $\sbp$ and decreases with $\kappa$. This holds in general, since by Eq.~\eqref{eq:integral}, at fixed $r^2>\kappa\Md^2$, $H$ increases with $\kappa$ and decreases with $\sbp$, while $H'>0$ at a nondegenerate event horizon. For $\kappa=0$ the event horizon shrinks to zero as $\sbp\to-4/\pi$, while for $\kappa>0$ it starts at the degenerate horizon, where $r_+=r_-=r_{\rm e}$. The inner horizon starts at the same point and initially moves inwards as $\sbp$ increases. For $\kappa=0.3$ and $0.6$ it reaches the center at the lower edge of the region~\eqref{eq:lobe}, is absent inside it and reappears from $r=0$ at its upper edge, whereas for $\kappa=0.9>2/\pi$ it exists throughout the black hole domain. For $s>0$ and $\kappa\ll\sbp$ one finds $r_-\simeq\sqrt\kappa\,\Md$, so the inner horizon approaches the singularity as $\lambda_1\to0$, consistent with $F\to0$ at the center in Fig.~\ref{fig:metric}(b).

\subsection{Curvature invariants and horizon thermodynamics}
\label{sec:invariants}

Since $G^\mu{}_\nu=\mathcal T^\mu{}_\nu$, the Ricci tensor follows from the source~\eqref{eq:source}, $R^\mu{}_\nu=\mathcal T^\mu{}_\nu-\frac12\delta^\mu_\nu\mathcal T^\rho{}_\rho$. Using Eq.~\eqref{eq:background_equations} to eliminate $N'$ and $F'$, with $h$ defined below Eq.~\eqref{eq:H}, the eigenvalues of $R^\mu{}_\nu$ are
\begin{align}
 R^t{}_t&=\frac{2}{r^4}\left[s(h-F)-a\lambda_1\right], \label{eq:ricci}\\
 R^r{}_r&=\frac{2}{r^4}\left[s(h-3F)-a\lambda_1\right],\\
 R^\theta{}_\theta&=R^\phi{}_\phi=\frac{a}{r^2}\left(1+\frac{2\lambda_1}{r^2}\right),
\end{align}
so that
\begin{align}
 R&=\frac{2a}{r^2}+\frac{4s}{r^4}(h-2F),\label{eq:ricci-invariants}\\
 R_{\mu\nu}R^{\mu\nu}&=(R^t{}_t)^2+(R^r{}_r)^2+2(R^\theta{}_\theta)^2.
\end{align}
In four dimensions $R_{\mu\nu}R^{\mu\nu}=\mathcal T^\mu{}_\nu\mathcal T^\nu{}_\mu$, so this invariant is the square of the source. Being an eigenvalue of $R^\mu{}_\nu$, $R^\theta{}_\theta$ is a scalar; it depends on neither $s$ nor $M$ and diverges at $r=0$ for every $a>0$. Since $R_{\mu\nu}R^{\mu\nu}\geq2(R^\theta{}_\theta)^2$, the center is a curvature singularity on both branches and for either sign of $s$, even where $F$ has a finite limit, in agreement with Ref.~\cite{Alencar:2026gue}. The Kretschmann scalar follows from the nonzero components of the Riemann tensor in the static orthonormal frame,
\begin{align}
 &R_{\mu\nu\rho\sigma}R^{\mu\nu\rho\sigma}=\frac{4}{r^4}\left[h-F+\frac{2s(h-2F)-2a\lambda_1}{r^2}\right]^2\nonumber\\
 &\qquad+\frac{4}{r^4}\left[(h-F)^2+(1-F)^2+\frac{4s^2F^2}{r^4}\right],
 \label{eq:kretschmann}
\end{align}
where the first term is $4(R_{\hat t\hat r\hat t\hat r})^2$ and $R_{\hat t\hat r\hat t\hat r}$ coincides with the radial tidal component $\Er$ of Sec.~\ref{sec:tidal-tensor}. With $F$ from Eq.~\eqref{eq:F} or \eqref{eq:negative}, Eqs.~\eqref{eq:ricci}--\eqref{eq:kretschmann} give the three invariants in closed form.

At large radius, Eq.~\eqref{eq:asymptotics} gives
\begin{align}
 R&=\frac{2a}{r^2}-\frac{4(1-a)s}{r^4}+O(r^{-5}),\nonumber\\
 R_{\mu\nu}R^{\mu\nu}&=\frac{2a^2}{r^4}+\frac{8a^2\lambda_1}{r^6}+O(r^{-8}),\label{eq:invariants-infinity}\\
 R_{\mu\nu\rho\sigma}R^{\mu\nu\rho\sigma}&=\frac{4a^2}{r^4}+\frac{16aM}{r^5}+\frac{48M^2-16a\beta}{r^6}+O(r^{-7}),\nonumber
\end{align}
where $\beta\equiv a\lambda_1-(1-a)s$ is half the inverse-square coefficient of $F$. For $s=\lambda_1=0$ the three expansions terminate and give the Letelier invariants exactly. The leading terms are fixed by the string density alone; the quadratic invariants decay only as $r^{-4}$ because of the solid angle deficit, and the cloud dominates the Kretschmann scalar for $r\gg M/a$. The couplings first appear at order $r^{-4}$ in $R$ and $r^{-6}$ in the quadratic invariants, where the Kretschmann scalar depends on them only through $\beta$.

Near the center the leading behavior depends on the branch (Table~\ref{tab:invariants}). On the single-function branch the quadratic invariants grow as in the Reissner--Nordstr\"om geometry with $Q^2\to2a\lambda_1$, while $R$ keeps its Letelier value because the $\lambda_1$ part of the source is traceless. For $s>0$, $F$ stays finite at the center (Sec.~\ref{sec:horizons}), but the divergence of $N$ enters the curvature through $N'/N$; the invariants, controlled by $h$, then diverge faster than in the Letelier geometry, while the mass-dependent contributions are exponentially suppressed. For $s<0$ the term $Ke^{|s|/r^2}/r$ of $F$ dominates and the invariants diverge exponentially, except on the curve $K=0$, where the $s>0$ row applies. For $s\neq0$ these leading terms require $r^2\ll|s|$, so the single-function behavior is recovered at fixed $r$ as $s\to0$.

\begin{table}
\caption{Leading terms of the curvature invariants as $r\to0$. Near the center $h\simeq-2a\lambda_1/r^2$ for $\lambda_1\neq0$ and $h=1-a$ for $\lambda_1=0$; for $s<0$ and $K\neq0$, $F\simeq Ke^{|s|/r^2}/r$, Eq.~\eqref{eq:K}.}
\label{tab:invariants}
\setlength{\tabcolsep}{4pt}
\begin{ruledtabular}
\begin{tabular}{lccc}
 & $R$ & $R_{\mu\nu}R^{\mu\nu}$ & $R_{\mu\nu\rho\sigma}R^{\mu\nu\rho\sigma}$\\
Letelier & $2a/r^2$ & $2a^2/r^4$ & $48M^2/r^6$\\
$s=0$, $\lambda_1\neq0$ & $2a/r^2$ & $16a^2\lambda_1^2/r^8$ & $224a^2\lambda_1^2/r^8$\\
$s>0$ or $K=0$ & $4sh/r^4$ & $8s^2h^2/r^8$ & $16s^2h^2/r^8$\\
$s<0$, $K\neq0$ & $-8sF/r^4$ & $40s^2F^2/r^8$ & $80s^2F^2/r^8$\\
\end{tabular}
\end{ruledtabular}
\end{table}

The Hawking temperature and Wald entropy of the parent theory are~\cite{Alencar:2026gue,Wald:1993nt,Iyer:1994ys}
\begin{align}
 T_H&=\frac{e^{s/r_+^2}}{4\pi r_+}\left(1-a-\frac{2a\lambda_1}{r_+^2}\right),\\
 S_W&=\pi\left[r_+^2-2a(\lambda_1+\lambda_2+\lambda_3)\right].
 \label{eq:thermo}
\end{align}
The temperature refers to the Killing vector $\partial_t$, with the time coordinate fixed by the condition $N\to1$ at infinity; with respect to the normalized time $\tilde t=\sqrt{1-a}\,t$ of Sec.~\ref{sec:normalization} it becomes $\widetilde T_H=T_H/\sqrt{1-a}$. At fixed $a$ and couplings, Eqs.~\eqref{eq:horizon} and \eqref{eq:H} give the first law $dM=T_H\,dS_W$, with $\lambda_3$ entering $S_W$ only as a constant; these relations serve as consistency checks of the background.

\section{Geodesics}
\label{sec:geodesics}

\subsection{Equations of motion and effective potential}
\label{sec:normalization}

The motion of test particles follows from the Lagrangian
\begin{equation}
 2\mathcal L=-A\dot t^2+\frac{\dot r^2}{F}+r^2\left(\dot\theta^2+\sin^2\theta\,\dot\phi^2\right)=-\varepsilon,
 \label{eq:lagrangian}
\end{equation}
where $\varepsilon=1$ for timelike and $\varepsilon=0$ for null geodesics, and a dot denotes differentiation with respect to proper time or to an affine parameter, respectively. Spherical symmetry allows us to restrict the motion to the equatorial plane $\theta=\pi/2$. The Killing vectors $\partial_t$ and $\partial_\phi$ give the conserved energy and angular momentum,
\begin{equation}
 E=A\dot t,\qquad L=r^2\dot\phi,
 \label{eq:constants}
\end{equation}
per unit mass for timelike geodesics, and $b=L/E$ is the impact parameter of null geodesics. Since $A/F=N^2$, Eq.~\eqref{eq:lagrangian} becomes
\begin{equation}
 N^2\dot r^2+V_\varepsilon(r)=E^2,\qquad V_\varepsilon=A\left(\varepsilon+\frac{L^2}{r^2}\right).
 \label{eq:geodesic}
\end{equation}

The effective potential contains only $A$, while the lapse multiplies the radial kinetic term. Circular orbits, $V_\varepsilon=E^2$ and $V_\varepsilon'=0$, and their stability are therefore those of a single-function metric with potential $A$. The radial motion along a given orbit and the shape of noncircular orbits depend also on $N$, as the orbit equation shows,
\begin{equation}
 \left(\frac{dr}{d\phi}\right)^2=\frac{r^4}{N^2L^2}\left[E^2-V_\varepsilon(r)\right].
 \label{eq:orbit}
\end{equation}
Using Eq.~\eqref{eq:background_equations}, the logarithmic derivative of $A$, which controls the circular orbits, is algebraic in $F$,
\begin{equation}
 \frac{rA'}{A}=\frac{h}{F}-1-\frac{2s}{r^2},
 \label{eq:logA}
\end{equation}
with $h$ defined in Sec.~\ref{sec:energy}.

\begin{figure*}
\includegraphics[width=.9\textwidth]{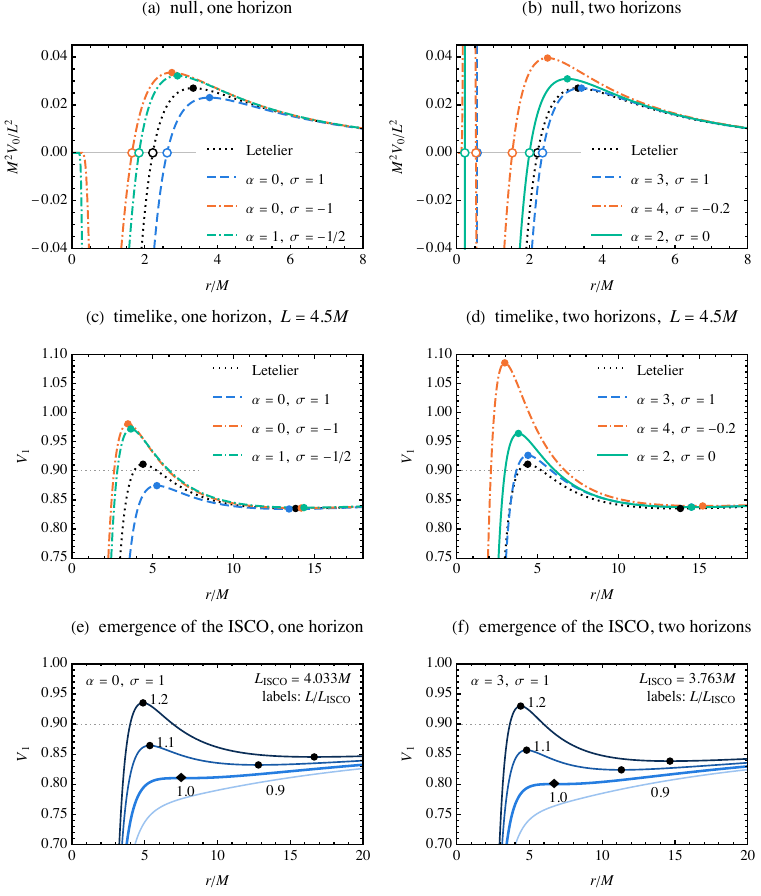}
\caption{Effective potentials for $a=0.1$ in black holes with one horizon (left) and with two horizons (right). Line styles indicate the sign of $s$: dotted for the Letelier black hole, repeated in both columns as reference, dashed for $s>0$, dash-dotted for $s<0$, and solid for $s=0$ with $\lambda_1\neq0$. The cases $\alpha=0$, $\sigma=\pm1$ and $\alpha=2$, $\sigma=0$ are those of Fig.~\ref{fig:metric}, and $\alpha=3$, $\sigma=1$ lies on the shadow-blind line~\eqref{eq:blind}. (a), (b) Null potential $V_0/L^2=A/r^2$; open circles mark the horizons and filled circles the exterior photon spheres, where the maximum equals $1/b_c^2$. (c), (d) Timelike potential with $L=4.5M$ outside the event horizon; filled circles mark the unstable and stable circular orbits. (e), (f) Emergence of the ISCO for $\alpha=0$, $\sigma=1$ and for $\alpha=3$, $\sigma=1$: $V_1$ for $L/L_{\rm ISCO}=0.9$, $1$, $1.1$ and $1.2$, with $L_{\rm ISCO}=4.033M$ and $3.763M$, respectively; the diamond marks the ISCO and filled circles the circular orbits. In (c)--(f) the thin dotted line marks the asymptotic value $1-a$, and $V_1$ vanishes at the event horizon, below the plotted range.}
\label{fig:veff}
\end{figure*}

Except for radial null geodesics, for which $V_0=0$, the effective potential has the sign of $A=N^2F$ and vanishes at every horizon. Figure~\ref{fig:veff} shows $V_0$ and $V_1$ for $a=0.1$ in black holes with one horizon (left column) and with two horizons (right column), including the configurations of Fig.~\ref{fig:metric}. Outside the event horizon the two classes are alike: $V_0$ has a single maximum, at the photon sphere (Sec.~\ref{sec:null}), and when $L$ exceeds its value $L_{\rm ISCO}$ at the innermost stable circular orbit (ISCO), $V_1$ has a maximum and a minimum, at unstable and stable circular orbits (Sec.~\ref{sec:kepler}).

The two classes differ inside the event horizon, which determines whether geodesics reach the central singularity. For a nonextremal black hole with one horizon, $V_\varepsilon<0$ for $0<r<r_+$, and geodesics that cross the event horizon have no turning point. With two horizons, $V_\varepsilon<0$ between them and $V_\varepsilon>0$ for $r<r_-$. For $s\geq0$ the potential grows without bound as $r\to0$, so timelike geodesics and null geodesics with $L\neq0$ are reflected inside $r_-$, as in the Reissner--Nordstr\"om interior. For $s<0$, where $A\simeq Ke^{-|s|/r^2}/r$ with $K>0$, Eq.~\eqref{eq:K}, the barrier inside $r_-$ has a finite height, and geodesics with $E^2$ above its maximum reach the center.

Radial null geodesics are governed by the lapse alone. Equation~\eqref{eq:geodesic} gives $\dot r=\pm E/N$, so the affine parameter needed to reach the center from a radius $r$, $E^{-1}\int_0^rN\,du$, is finite for $s\leq0$ and infinite for $s>0$. Therefore, for $s>0$ with two horizons no causal geodesic reaches the curvature singularity at a finite value of its affine parameter, unlike the case $s=0$.

For $0<a<1$ the functions $A$ and $F$, and hence $V_1$, tend to $1-a$. With the normalized time $\tilde t=\sqrt{1-a}\,t$, which is the proper time of static observers at infinity, and $\tilde r=r/\sqrt{1-a}$, the asymptotic metric reads
\begin{equation}
 ds^2\simeq-d\tilde t^2+d\tilde r^2+(1-a)\tilde r^2d\Omega^2,
\end{equation}
which displays the solid angle deficit. The conserved quantities defined with $\tilde t$ are $\widetilde E=E/\sqrt{1-a}$ and $\widetilde b=L/\widetilde E=\sqrt{1-a}\,b$, and the normalized temporal potential is $\widetilde A=A/(1-a)$; a particle at rest at infinity has $\widetilde E=1$, i.e., $E^2=1-a$. In these coordinates $\widetilde A\simeq1-2M/[(1-a)^{3/2}\tilde r]$, so the coefficient of $1/\tilde r$ differs both from $M$ and from the mass measured by distant orbits, Eq.~\eqref{eq:dynmass}. Energies, impact parameters and masses must therefore be compared with a specified normalization~\cite{Alencar:2026gue,Brown:1992br}.

\subsection{Null geodesics and photon sphere}
\label{sec:null}

\begin{figure}
\includegraphics[width=\columnwidth]{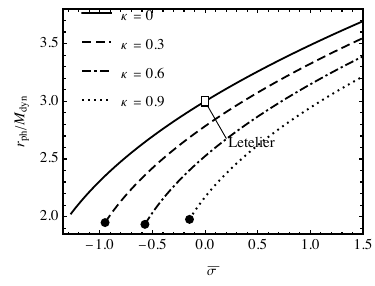}
\caption{Radius of the photon sphere in units of $\Md$ as a function of $\sbp$ for fixed $\kappa$, along the lines of Fig.~\ref{fig:horizons}. Filled circles mark the photon-sphere radii of the extremal black holes, where the curves with $\kappa>0$ start, and the open square marks the Letelier black hole. For $\kappa=0$ the curve starts at $\sbp=-4/\pi$, where $r_+\to0$.}
\label{fig:photon}
\end{figure}

For null geodesics $V_0=AL^2/r^2$, and circular orbits satisfy~\cite{PerlickTsupko2022}
\begin{equation}
 \left(\frac{A}{r^2}\right)'=0,\qquad \rph A'(\rph)-2A(\rph)=0,
 \label{eq:photon}
\end{equation}
with $E^2=V_0(\rph)$, i.e., $b_c^2=\rph^2/A(\rph)$. The relevant unstable capture orbit is a local maximum of $A/r^2$, and rays from infinity with $b<b_c$ are captured; in Fig.~\ref{fig:veff}(a) and (b) these maxima, marked by filled circles, equal $1/b_c^2$. By Eq.~\eqref{eq:logA}, the condition $rA'=2A$ becomes
\begin{equation}
 \left(3+\frac{2s}{\rph^2}\right)F(\rph)=1-a-\frac{2a\lambda_1}{\rph^2}.
 \label{eq:ph-exact}
\end{equation}
The critical impact parameter then takes the closed form
\begin{equation}
 b_c^2=\frac{\rph^2}{A(\rph)}=e^{-2s/\rph^2}\frac{\rph^2(3\rph^2+2s)}{(1-a)\rph^2-2a\lambda_1},
 \label{eq:b-exact}
\end{equation}
in which the mass enters only through $\rph$. For $s=0$, Eq.~\eqref{eq:ph-exact} reduces to $(1-a)r^2-3Mr+4a\lambda_1=0$, whose larger root is
\begin{equation}
 r_{\mathrm{ph}}^{(0)}=\frac{3M+\sqrt{9M^2-16a(1-a)\lambda_1}}{2(1-a)}.
\end{equation}
For $s\neq0$ the condition is transcendental and is solved numerically with the full function~\eqref{eq:F} or \eqref{eq:negative}. Since $A/(1-a)$ in units of $\Md$ depends only on $(\kappa,\sbp)$, so does $\rph/\Md$. In all black holes with $-1\leq\kappa\leq1.5$ and $\sbp\leq1.5$ that we examined, there is a single circular null orbit outside the event horizon, and it is a maximum of $A/r^2$. Figure~\ref{fig:photon} shows its radius along the lines of Fig.~\ref{fig:horizons}. Like the event horizon, the photon sphere grows with $\sbp$ and shrinks with $\kappa$ throughout this range. Unlike the event horizon, it stays away from the center at the boundary of the black hole domain. For $\kappa=0$, $r_+\to0$ as $\sbp\to-4/\pi$, while $\rph\to2.03\Md$. On the curve of degenerate horizons $\rph$ lies between $1.93\Md$ and $2.15\Md$ for $0<\kappa\leq1.5$, with $\rph=2\Md$ for the extremal single-function black hole, $\kappa=1$, so that $\rph\geq1.93\Md$ throughout the region examined.

When $s<0$ and $K>0$, $A/r^2$ also has a maximum inside the inner horizon, at the top of the finite barrier described in Sec.~\ref{sec:normalization}. This second circular null orbit is unstable and lies behind both horizons, so it does not affect the shadow; in the range above no other black hole has a circular null orbit inside $r_-$. The black hole with $\alpha=3$ and $\sigma=1$ in Fig.~\ref{fig:veff}(b) lies on the shadow-blind line of Sec.~\ref{sec:blindline}: its maximum has the Letelier height, since $b_c$ differs by $4\times10^{-5}$, although its photon sphere is $3\%$ larger.

\subsection{Timelike circular orbits and dynamical mass}
\label{sec:kepler}

For $\varepsilon=1$, the conditions $V_1=E^2$ and $V_1'=0$ give the energy, angular momentum and angular velocity of circular orbits,
\begin{align}
 E^2&=\frac{2A^2}{2A-rA'},\qquad L^2=\frac{r^3A'}{2A-rA'},\nonumber\\
 \Omega^2&=\left(\frac{d\phi}{dt}\right)^2=\frac{A'}{2r}.
 \label{eq:circular}
\end{align}
They exist where $0<rA'/A<2$, which in the configurations examined is the whole region outside the photon sphere, and Eq.~\eqref{eq:logA} expresses them through $F$ and $N$ without derivatives. The velocity measured by a static observer is $v^2=rA'/(2A)$, which tends to unity at the photon sphere.

At large radius $\Omega^2\simeq M/r^3$ in the coordinate time of Eq.~\eqref{eq:metric}, hence $\Omega^2=M/[(1-a)r^3]$ in the normalized time $\tilde t$, and $v^2\simeq M/[(1-a)r]$. Kepler's third law in terms of the areal radius therefore assigns the dynamical mass
\begin{equation}
 \Md=\frac{M}{1-a}.
 \label{eq:dynmass}
\end{equation}

Circular orbits are stable where $V_1''>0$. The ISCO satisfies $V_1''=0$, i.e., $rAA''-2rA'^2+3AA'=0$, which in terms of $u\equiv rA'/A$ reads $ru'=u(u-2)$. With Eqs.~\eqref{eq:background_equations} and \eqref{eq:logA} it becomes a quadratic condition on $F$,
\begin{equation}
 (3+4x+4x^2)F^2+2h^2=[(3+2x)h+2(1-a)]F,
 \label{eq:isco-exact}
\end{equation}
with $x=s/r^2$. For the Letelier black hole its root at finite radius is $F=2(1-a)/3$, i.e., $r_{\rm ISCO}=6\Md$, and for $s=0$ it reduces, in units of $\Md$, to the Reissner--Nordstr\"om condition with $Q^2/M^2\to\kappa$. For $s\neq0$ it is solved with the full function~\eqref{eq:F} or \eqref{eq:negative}; since $A/(1-a)$ in units of $\Md$ depends only on $(\kappa,\sbp)$, so does $r_{\rm ISCO}/\Md$.

Panels (e) and (f) of Fig.~\ref{fig:veff} show how the ISCO appears as $L$ increases. For $L<L_{\rm ISCO}$, $V_1$ increases monotonically outside the horizon and there is no circular orbit with that angular momentum. At $L=L_{\rm ISCO}$ a maximum and a minimum of $V_1$ appear together at an inflection point, the ISCO, and for $L>L_{\rm ISCO}$ they separate into the unstable and the stable circular orbit, as in Fig.~\ref{fig:veff}(c) and (d). As $L\to\infty$ the unstable orbit approaches the photon sphere and the stable one recedes to infinity. The ISCO sets the location of the first emission profile of Sec.~\ref{sec:intensity}.

To linear order in the couplings, Eq.~\eqref{eq:weak} gives $A/(1-a)=1-2\Md/r+\kappa\Md^2/r^2-2\sbp\Md^3/r^3$, and Eqs.~\eqref{eq:circular} and \eqref{eq:isco-exact} yield
\begin{align}
 r_{\rm ISCO}&=\Md\left(6-\frac{3\kappa}{2}+\frac{19\sbp}{18}\right),\\
 L_{\rm ISCO}^2&=\Md^2\left(12-\frac{10\kappa}{3}+\frac{14\sbp}{9}\right),\\
 \widetilde E_{\rm ISCO}&=\frac{2\sqrt2}{3}\left(1-\frac{3\kappa-2\sbp}{216}\right).
 \label{eq:isco-linear}
\end{align}
The energy at the ISCO sets the radiative efficiency $\eta=1-\widetilde E_{\rm ISCO}$ of a geometrically thin disk whose gas follows circular geodesics down to the ISCO, with no torque at its inner edge and neglecting the capture of radiation by the black hole. This idealized disk is distinct from the static emitters used to model the images in Sec.~\ref{sec:intensity}, which serve only to probe the geometry. The energy at the ISCO depends on the couplings through the same combination as the critical impact parameter, Eq.~\eqref{eq:linear-shadow}. At this order its relative change is one twelfth of that of $b_c$, and both vanish on the shadow-blind line~\eqref{eq:blind}, where $r_{\rm ISCO}=(6+\kappa/12)\Md$ and $L_{\rm ISCO}^2=(12-\kappa)\Md^2$. For the black hole with $\alpha=3$ and $\sigma=1$ on that line, Fig.~\ref{fig:veff}(f), the full metric gives $r_{\rm ISCO}=6.049\Md$ and $L_{\rm ISCO}=3.763M$, against $6\Md$ and $3.849M$ for Letelier, while $\widetilde E_{\rm ISCO}$ differs from $2\sqrt2/3$ by $5\times10^{-5}$.

\begin{figure}
\includegraphics[width=\columnwidth]{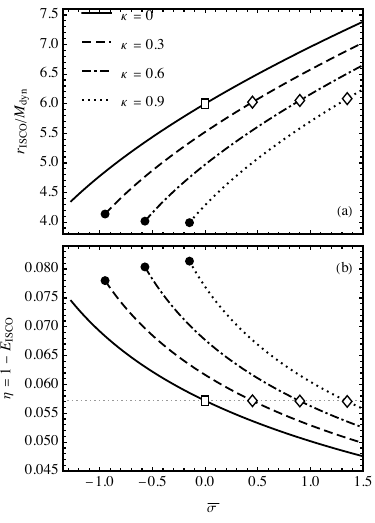}
\caption{(a) Radius of the ISCO and (b) radiative efficiency $\eta=1-\widetilde E_{\rm ISCO}$ of a thin disk, as functions of $\sbp$ for fixed $\kappa$, along the lines of Fig.~\ref{fig:horizons}. Filled circles mark the ISCO radii and efficiencies of the extremal black holes, open squares the Letelier black hole and open diamonds the points on the shadow-blind line~\eqref{eq:blind}, $\sbp=3\kappa/2$. The dotted line in (b) is the Letelier efficiency $1-2\sqrt2/3$.}
\label{fig:isco}
\end{figure}

Figure~\ref{fig:isco} shows the radius of the ISCO and the radiative efficiency $\eta=1-\widetilde E_{\rm ISCO}$ obtained with the full metric along the lines of Fig.~\ref{fig:horizons}. In the range of Sec.~\ref{sec:null}, Eq.~\eqref{eq:isco-exact} has a single root outside the photon sphere, and circular orbits are unstable between the photon sphere and the ISCO and stable outside it. Like the event horizon and the photon sphere, $r_{\rm ISCO}$ grows with $\sbp$ and decreases with $\kappa$, while $\eta$ decreases with $\sbp$ and grows with $\kappa$. The ISCO also stays away from the center at the boundary of the black hole domain. For $\kappa=0$, $r_{\rm ISCO}\to4.35\Md$ as $\sbp\to-4/\pi$, and on the curve of degenerate horizons $r_{\rm ISCO}$ has a minimum of $3.99\Md$ at $\kappa\simeq0.84$, close to the value $4\Md$ of the extremal single-function black hole, $\kappa=1$. In the region examined, therefore, $r_{\rm ISCO}\geq3.99\Md$ and $\eta<0.082$, compared with $6\Md$ and $0.0572$ for Letelier. The points of the shadow-blind line marked in Fig.~\ref{fig:isco} illustrate Eq.~\eqref{eq:isco-linear}: for $\kappa\leq0.9$ their efficiency differs from the Letelier value by less than $0.3\%$, whereas $r_{\rm ISCO}$ is up to $1.4\%$ larger.

\subsection{Periapsis precession}
\label{sec:precession}

For nearly circular orbits, Eq.~\eqref{eq:geodesic} gives small radial oscillations around a circular orbit of radius $r$ with proper frequency $\omega_r^2=V_1''/(2N^2)$, while $\dot\phi=L/r^2$. The periapsis advances by $\Delta\phi=2\pi[L/(r^2\omega_r)-1]$ per radial period, and Eqs.~\eqref{eq:circular} and \eqref{eq:logA} give
\begin{equation}
 \frac{L^2}{r^4\omega_r^2}=\frac{u}{F\,[ru'+u(2-u)]},\qquad u=\frac{rA'}{A}.
 \label{eq:precession}
\end{equation}
The denominator vanishes at the ISCO, Eq.~\eqref{eq:isco-exact}, where $\omega_r\to0$. Through $u$ the precession depends on $A$, as the circular orbits do, but the explicit factor $F=A/N^2$ carries the lapse. At large radius, with $y=\Md/r$ and the expansion of $A$ given in Sec.~\ref{sec:kepler}, Eq.~\eqref{eq:precession} gives, up to terms of order $y^3$,
\begin{align}
 \Delta\phi&=2\pi\left(\frac{\mathcal K}{\sqrt{1-a}}-1\right),\\
 \mathcal K&=1+\left(3-\frac\kappa2\right)y+\left(\frac{27}{2}-6\kappa-\frac{\kappa^2}{8}+4\sbp\right)y^2,
 \label{eq:precession-weak}
\end{align}
The string density enters through the conical prefactor, $\kappa$ at the first relativistic order and $\sbp$ only at the second, where the lapse contributes one quarter of its coefficient and the inverse-cube term of $A$ the rest. For the Letelier black hole $N=1$, and Eq.~\eqref{eq:orbit} is the Schwarzschild orbit equation with mass $\Md$, energy $\widetilde E$ and azimuth $\sqrt{1-a}\,\phi$. The relativistic advance at fixed $r/\Md$ is thus the Schwarzschild one rescaled by $(1-a)^{-1/2}$, and a purely conical term $2\pi[(1-a)^{-1/2}-1]\simeq\pi a$ per revolution is added. The deflection of light has the same structure (Sec.~\ref{sec:rays}), and its conical term has the same origin as the one found in Ref.~\cite{Silva:2026opt}.

For eccentric orbits with semi-latus rectum $p$, the first relativistic order does not depend on the eccentricity,
\begin{equation}
 \Delta\phi\simeq2\pi\left(\frac{1}{\sqrt{1-a}}-1\right)+\frac{\pi(6-\kappa)}{\sqrt{1-a}}\frac{\Md}{p},
 \label{eq:precession-p}
\end{equation}
as we verified by integrating Eq.~\eqref{eq:orbit} with the full metric for eccentricities up to $0.88$; $\sbp$ and the lapse enter only at the next order. For S2, $6\pi\Md/p$ is the Schwarzschild precession, about $12'$ per orbit, so that for $a\ll1$ Eq.~\eqref{eq:precession-p} gives $f_{\mathrm{SP}}\simeq1+900a-\kappa/6$, to be compared with $f_{\mathrm{SP}}=0.918\pm0.128$ times the general relativistic prediction, obtained from the S2 data alone~\cite{GRAVITY:2024tth}; we do not use the value that combines several stars, since the coefficient of $a$ depends on the orbit. At $2\sigma$ this requires $-0.34\lesssim900a-\kappa/6\lesssim0.17$, if the cloud extends to the S2 orbit. For $\kappa=0$ it gives $a\lesssim2\times10^{-4}$, which suggests that the corrections of order $a$ that the conical geometry would induce on the astrometric determination of the mass and distance of Sgr A* are also small in this sector. For negligible $a$ it gives $-1.0\lesssim\kappa\lesssim2.0$, weaker than the shadow bound on the $\sbp=0$ axis (Sec.~\ref{sec:eht}). These bounds are estimates. The measured $f_{\mathrm{SP}}$ comes from fits of a post-Newtonian orbit in an asymptotically flat geometry, and a definitive bound would require refitting the data with the conical geometry; in addition, $a$ and $\kappa$ partially compensate in Eq.~\eqref{eq:precession-p}. At this order and at fixed $a$, the precession depends on the curvature couplings through $\kappa$ alone, whereas the shadow size depends on $3\kappa-2\sbp$, Eq.~\eqref{eq:linear-shadow}, so that the two observables constrain different combinations of the couplings, and the black holes of the shadow-blind line~\eqref{eq:blind} differ from Letelier in their precession. The two observables are therefore complementary, but at this order they cannot fix $a$, $\kappa$ and $\sbp$ together, and an independent determination of the string density would still be needed to remove the remaining degeneracy.

\subsection{Radial infall from rest}
\label{sec:infall}

For radial motion $L=0$. A massive particle released from rest at $r=r_b$ has $E^2=A(r_b)$, and Eq.~\eqref{eq:geodesic} gives
\begin{equation}
 \dot r^2=\frac{A(r_b)-A(r)}{N^2(r)}.
 \label{eq:infall}
\end{equation}
The proper time and the coordinate time of fall from $r_b$ to $r$ are
\begin{align}
 \tau(r)&=\int_r^{r_b}\frac{N(u)\,du}{\sqrt{A(r_b)-A(u)}}, \label{eq:infall-times}\\
 t(r)&=\sqrt{A(r_b)}\int_r^{r_b}\frac{N(u)\,du}{A(u)\sqrt{A(r_b)-A(u)}}.
\end{align}
The proper time to reach the horizon, $\tau_+=\tau(r_+)$, is finite, whereas $t$ diverges logarithmically at a nondegenerate horizon. Below the event horizon the fall follows the interior potentials of Sec.~\ref{sec:normalization}: with two horizons the particle is reflected inside $r_-$ for $s\geq0$, and for $s<0$ unless $A(r_b)$ exceeds the height of the barrier. With one simple horizon it reaches the center at finite proper time, except for $\lambda_1=0$ and $s>0$, where $F\simeq-(1-a)r^2/(2s)$ near $r=0$ and $\tau$ diverges logarithmically. Infall from rest at infinity corresponds to $E^2=1-a$, i.e., $\widetilde E=1$, the energy used in the tidal analysis of Sec.~\ref{sec:tidal}.

For the Letelier black hole $N=1$ and $A(r_b)-A(r)=2M(1/r-1/r_b)$, so the fall is the Newtonian one with mass $M$ in terms of the areal radius,
\begin{equation}
 \tau(r)=\sqrt{\frac{r_b^3}{2M}}\left[\sqrt{x(1-x)}+\arccos\sqrt x\,\right],\qquad x=\frac{r}{r_b},
 \label{eq:tau-letelier}
\end{equation}
and the string density enters only through $r_+=2M/(1-a)$. Table~\ref{tab:infall} lists $\tau_+$ for release at $r_b=10M$ with $a=0.1$. Three effects enter Eq.~\eqref{eq:infall-times}: the position of the horizon, where the fall ends, the difference $A(r_b)-A(r)$, which sets the radial velocity, and the lapse, which lengthens the fall for $s>0$, where $N>1$, and shortens it for $s<0$. The last column of Table~\ref{tab:infall} sets $N=1$ in Eq.~\eqref{eq:infall-times} at fixed $A$, which isolates the lapse; its departure from unity combines the other two effects. For $\alpha=0$ and $\sigma=1$ these dominate and the fall is $1.6\%$ shorter than in Letelier, whereas on the shadow-blind line the lapse accounts for most of the increase of $\tau_+$, which enters the comparison of Sec.~\ref{sec:blind}.

\begin{table}
\caption{Proper time of radial fall from rest at $r_b=10M$ to the event horizon for $a=0.1$, in units of $M$, and its ratio to the Letelier value. The last column gives the same ratio with $N$ set to unity in Eq.~\eqref{eq:infall-times}, which isolates the effect of the lapse.}
\label{tab:infall}
\begin{ruledtabular}
\begin{tabular}{rrcccc}
$\alpha$ & $\sigma$ & $r_+/M$ & $\tau_+/M$ & $\tau_+/\tau_+^{\rm L}$ & $N=1$\\
0 & $0$    & 2.2222 & 33.44 & 1     & 1\\
0 & $+1$   & 2.6143 & 32.89 & 0.984 & 0.961\\
0 & $-1$   & 1.6510 & 33.94 & 1.015 & 1.045\\
2 & $0$    & 2.0000 & 34.57 & 1.034 & 1.034\\
2 & $+1$   & 2.4501 & 33.95 & 1.015 & 0.991\\
2 & $-1$   & 1.1166 & 35.21 & 1.053 & 1.092\\
1 & $+1/3$ & 2.2706 & 33.80 & 1.011 & 1.002\\
3 & $+1$   & 2.3588 & 34.52 & 1.032 & 1.007\\
\end{tabular}
\end{ruledtabular}
\end{table}

\section{Shadow and optical appearance}
\label{sec:shadow}

\subsection{Angular radius and observer normalization}
\label{sec:angular}

For a static observer at areal radius $r_o$ outside the photon sphere, the shadow angular radius satisfies
\begin{equation}
 \sin^2\vartheta_{\rm sh}=\frac{A(r_o)}{r_o^2}\frac{r_{\rm ph}^2}{A(r_{\rm ph})}=\frac{b_c^2A(r_o)}{r_o^2},
 \label{eq:shadow}
\end{equation}
since the photon sphere is the only circular null orbit outside the horizon in the range examined (Sec.~\ref{sec:null}) and therefore separates captured and escaping rays. Equation~\eqref{eq:shadow} is invariant under constant rescalings of the time coordinate and does not assume asymptotic flatness. For $r_o\gg\rph$,
\begin{equation}
 \vartheta_{\mathrm{sh}}\simeq\frac{\sqrt{1-a}\,b_c}{r_o}=\frac{\widetilde b_c}{r_o}\simeq\frac{b_c}{d_o},
 \label{eq:observer}
\end{equation}
where $d_o\simeq r_o/\sqrt{1-a}$ is the proper radial distance at leading order. The shadow radius inferred from an areal distance, $R_{\mathrm{sh}}\equiv\sqrt{1-a}\,b_c$, and the one inferred from a proper radial distance, $b_c$, therefore differ by a factor $\sqrt{1-a}$. We quote $R_{\mathrm{sh}}$, which equals the critical impact parameter in normalized time. For Letelier, $R_{\mathrm{sh}}=3\sqrt3M/(1-a)=3\sqrt3\Md$. We refer to $\widetilde b_c$ as the asymptotic capture scale and use $\vartheta_{\rm sh}$ for the angular observable at a specified observer. The factor $A(r_o)$ in Eq.~\eqref{eq:shadow} matters when two observers are compared at the same finite areal radius (Sec.~\ref{sec:disk}).

\subsection{Weak-coupling expansion at fixed mass}
\label{sec:weak}

To first order in $s$ at fixed $M$ (Appendix~\ref{app:weak}), the outer horizon and the photon sphere of the Letelier background, i.e., with $\lambda_1=0$, move to
\begin{equation}
 r_+=\frac{2M}{1-a}+\frac{(1-a)s}{2M},\qquad \rph=\frac{3M}{1-a}+\frac{5(1-a)s}{9M},
 \label{eq:weak-letelier}
\end{equation}
and, to linear order in both couplings, the critical impact parameter becomes
\begin{align}
 \frac{b_c}{b_L}&\simeq1-\frac{(1-a)a\alpha}{3}+\frac{(1-a)^2\sigma}{9}\nonumber\\
 &=1-\frac{\kappa}{6}+\frac{\sbp}{9},
 \label{eq:linear-shadow}
\end{align}
where $b_L=3\sqrt3M/(1-a)^{3/2}$ is the Letelier value. At fixed mass and to this order, $\sigma>0$ enlarges the horizon, the photon sphere and the capture cross section, while $\sigma<0$ reduces them; a positive $\alpha$ reduces them. These trends hold with the full metric, since the event horizon, the photon sphere and $b_c$ in units of $\Md$ grow with $\sbp$ and decrease with $\kappa$ throughout the range examined (Secs.~\ref{sec:horizons}, \ref{sec:null} and \ref{sec:eht}). The leading effect of $s$ on the optical potential is an inverse-cube term proportional to the mass [Eq.~\eqref{eq:weak}]. Near a characteristic radius $r_*$ the control parameters of the expansion are $|s|/r_*^2$ and $|a\lambda_1|/r_*^2$, and a parameter which is small in units of $M$ need not remain small close to the singular center. Table~\ref{tab:optics} compares Eq.~\eqref{eq:weak-orbits} with the full metric, obtained from Eqs.~\eqref{eq:ph-exact} and \eqref{eq:b-exact}. In the cases listed, the first-order expression reproduces $b_c$ to better than $0.6\%$ for $|\sigma|\leq0.5$ and $3.1\%$ for $|\sigma|\leq1$. The largest deviations occur for $\sigma<0$, where the horizon and photon sphere move inwards and $|s|/\rph^2$ grows.

\subsection{A shadow-blind direction in coupling space}
\label{sec:blindline}

The two corrections in Eq.~\eqref{eq:linear-shadow} have opposite signs for $\alpha>0$ and $\sigma>0$, and they cancel on the line
\begin{equation}
 \sigma=\frac{3a\alpha}{1-a}\;\Longleftrightarrow\;\lambda_2=\frac{3a}{1-a}\lambda_1\;\Longleftrightarrow\;\sbp=\frac{3\kappa}{2}.
 \label{eq:blind}
\end{equation}
Expanding $A$ along Eq.~\eqref{eq:blind} to third order in $s$ and maximizing $A/r^2$, the second-order term also vanishes and (Appendix~\ref{app:weak})
\begin{equation}
 b_c=b_L\left[1-\frac{8(1-a)^6}{98415}\sigma^3+O(\sigma^4)\right].
 \label{eq:cubic}
\end{equation}At fixed $M$ and $a$ the asymptotic capture scale is therefore insensitive through second order along Eq.~\eqref{eq:blind}, although the horizon and photon sphere are displaced: at first order $r_+=2M/(1-a)+(1-a)s/(6M)$ and $\rph=3M/(1-a)+(1-a)s/(9M)$. For $a=0.1$ and $\sigma=1$ the full solution moves the photon sphere by about $3\%$ while $b_c/b_L-1=-3.8\times10^{-5}$. Equation~\eqref{eq:blind} is therefore the tangent at the origin of the curve on which $b_c=b_L$ exactly, which by Eqs.~\eqref{eq:linear-shadow} and \eqref{eq:cubic} is $\sbp=3\kappa/2+\kappa^3/405+O(\kappa^4)$. Black holes on the line~\eqref{eq:blind} are compared with Letelier in Sec.~\ref{sec:blind}.

\subsection{Bounds from the EHT shadow sizes}
\label{sec:eht}

The EHT results are expressed as bounds on the ratio between the angular radius of the shadow and the angular gravitational radius $\theta_g=\Md/D$, where the mass and distance are obtained from stellar or gas dynamics far from the horizon~\cite{EventHorizonTelescope:2021dqv,Vagnozzi:2022moj}, so that the mass entering $\theta_g$ is the dynamical mass~\eqref{eq:dynmass}. Identifying $\Md$ and the areal distance with the mass and distance inferred in this way is a prescription that we adopt, since those fits assume an asymptotically flat geometry; the independence of the normalized shadow size from $a$ derived below holds within this prescription. Taking $D=r_o$ and using Eq.~\eqref{eq:observer}, the quantity compared with the observations is
\begin{equation}
 \ShadowRatio\equiv\frac{\vartheta_{\mathrm{sh}}}{\theta_g}=\frac{R_{\mathrm{sh}}}{\Md}=3\sqrt3\,\frac{b_c}{b_L}.
 \label{eq:ratio}
\end{equation}
Since $A/(1-a)$ in units of $\Md$ depends only on $(\kappa,\sbp)$, so does $\ShadowRatio$, which equals $3\sqrt3$ for the Letelier black hole for every $a$; Eq.~\eqref{eq:linear-shadow} gives it at linear order. Our expression $R_{\mathrm{sh}}=\sqrt{1-a}\,b_c$ agrees with the one used for the Letelier--Alencar geometry in Ref.~\cite{Silva:2026opt} when $a$ is identified with its asymptotic deficit. Comparing $R_{\mathrm{sh}}$ with the observational intervals in units of the mass parameter $M$, as done there, gives instead $R_{\mathrm{sh}}/M=3\sqrt3/(1-a)$ in the Letelier limit and would yield $a\lesssim0.065$ from Sgr A* at $2\sigma$ under that mass prescription. The two bounds differ because they identify different parameters with the mass inferred from stellar orbits (Sec.~\ref{sec:kepler}).

\begin{figure}
\includegraphics[width=\columnwidth]{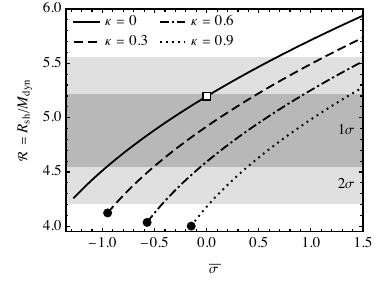}
\caption{Ratio $\ShadowRatio=R_{\mathrm{sh}}/\Md$ between the angular shadow radius and the angular gravitational radius, Eq.~\eqref{eq:ratio}, as a function of $\sbp$ for fixed $\kappa$, along the lines of Fig.~\ref{fig:horizons}. The dark and light gray bands are the $1\sigma$ and $2\sigma$ intervals of Sgr A*~\cite{Vagnozzi:2022moj}. Filled circles mark the shadow ratios of the extremal black holes and the open square the Letelier black hole, $\ShadowRatio=3\sqrt3$.}
\label{fig:R}
\end{figure}

For Sgr A* we use $4.55\lesssim\ShadowRatio\lesssim5.22$ at $1\sigma$ and $4.21\lesssim\ShadowRatio\lesssim5.56$ at $2\sigma$, following the Gaussian comparison that averages the Keck- and VLTI-based estimates~\cite{Vagnozzi:2022moj}. For M87* we use $4.31\lesssim\ShadowRatio\lesssim6.08$ at $1\sigma$, the symmetric comparison interval in Eq.~(14) of Ref.~\cite{EventHorizonTelescope:2021dqv}. Figure~\ref{fig:R} shows $\ShadowRatio$ from Eqs.~\eqref{eq:ph-exact} and \eqref{eq:b-exact} with the full metric along the lines of Fig.~\ref{fig:horizons}, together with the Sgr A* intervals, and Table~\ref{tab:eht} lists the allowed ranges of $\sbp$ on these lines and of $\kappa$ on the axis $\sbp=0$. The Schwarzschild value lies close to the upper $1\sigma$ limit of Sgr A*. Since $\ShadowRatio$ grows with $\sbp$, each line has an upper bound on $\sbp$, $\sbp\lesssim0.04$ at $1\sigma$ and $\sbp\lesssim0.68$ at $2\sigma$ for $\kappa=0$. A lower bound exists only where $\ShadowRatio$ at the boundary of the black hole domain lies below the observational interval. For $\kappa=0$, $\ShadowRatio\to4.26$ as $\sbp\to-4/\pi$, so the whole black hole domain with $\sbp<0$ on that line is allowed by Sgr A* at $2\sigma$, whereas for $\kappa>0$ the curves start at the degenerate horizons, where $\ShadowRatio\simeq4.0$--$4.1$, below the $2\sigma$ interval. On the $\sbp=0$ axis the normalized temporal potential takes the Reissner--Nordstr\"om form with $Q^2/M^2\to\kappa$, and $\kappa\lesssim0.64$ at $1\sigma$ and $\kappa\lesssim0.88$ at $2\sigma$.

\begin{table}
\caption{Intervals allowed by the shadow sizes of Sgr A*~\cite{Vagnozzi:2022moj} and M87*~\cite{EventHorizonTelescope:2021dqv}, from the full metric: ranges of $\sbp$ for the values of $\kappa$ of Fig.~\ref{fig:R} and range of $\kappa$ on the axis $\sbp=0$. A dash indicates that the bound is not reached inside the black hole domain.}
\label{tab:eht}
\begin{ruledtabular}
\begin{tabular}{lccc}
 & Sgr A* ($1\sigma$) & Sgr A* ($2\sigma$) & M87* ($1\sigma$)\\
\multicolumn{4}{l}{$\sbp$ at fixed $\kappa$}\\
$\kappa=0$   & $[-0.96,0.04]$ & $[\text{---},0.68]$ & $[-1.23,1.83]$\\
$\kappa=0.3$ & $[-0.51,0.49]$ & $[-0.87,1.13]$ & $[-0.77,2.28]$\\
$\kappa=0.6$ & $[-0.06,0.94]$ & $[-0.42,1.58]$ & $[-0.32,2.74]$\\
$\kappa=0.9$ & $[0.40,1.39]$ & $[0.03,2.03]$ & $[0.13,3.19]$\\
\multicolumn{4}{l}{$\kappa$ at $\sbp=0$}\\
 & $[-0.03,0.64]$ & $[-0.45,0.88]$ & $[-1.22,0.82]$\\
\end{tabular}
\end{ruledtabular}
\end{table}

\begin{figure}
\includegraphics[width=\columnwidth]{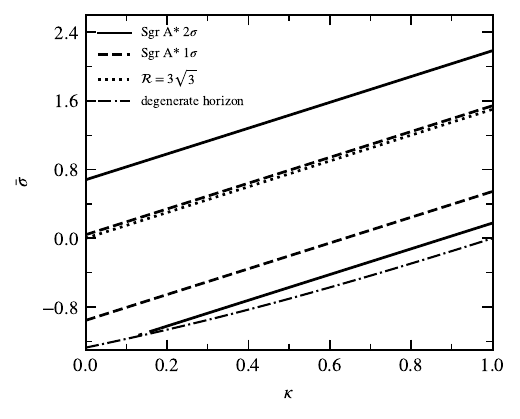}
\caption{Region of the $(\kappa,\sbp)$ plane allowed by the shadow size of Sgr A*. Solid (dashed) lines show $2\sigma$ ($1\sigma$) limits, with the allowed region between the two lines of each pair. The dotted line is $\ShadowRatio=3\sqrt3$, indistinguishable on this scale from $\sbp=3\kappa/2$. The dash-dotted line is the extremality boundary. Its endpoint at $\kappa=0$ is the limit in which the horizon reaches the center.}
\label{fig:eht}
\end{figure}

The allowed intervals of $\sbp$ shift by about $1.5\,\Delta\kappa$ from one line to the next, so in the $(\kappa,\sbp)$ plane the allowed region is a band around the line~\eqref{eq:blind}, $\sbp=3\kappa/2$ (Fig.~\ref{fig:eht}). Along this line, $\ShadowRatio/(3\sqrt3)-1=-1.7\times10^{-4}$ at $\kappa=0.9$ and $-4.4\times10^{-3}$ at $\kappa=3$, well below the quoted observational uncertainty. At linear order the asymptotic capture scale bounds $\sbp/9-\kappa/6$. The EHT calibration for Sgr A* includes Kerr and non-Kerr simulations~\cite{EventHorizonTelescope:2022metric}, while the M87* interval uses a calibration based on Kerr accretion simulations~\cite{EventHorizonTelescope:2021dqv}. We apply these intervals to the static geometries under the mass and distance identification above. A fit specific to a conical background would require revisiting both the calibration and the priors on the mass-to-distance ratio.

\subsection{Light trajectories and transfer functions}
\label{sec:rays}

We model the emitting matter as a geometrically and optically thin disk in the equatorial plane, viewed face-on by a distant static observer, and follow the classification of rays of Ref.~\cite{Gralla:2019xty}. A ray reaching the observer moves in a plane that contains the line of sight; measuring $\phi$ in this plane from the direction of the observer, the ray crosses the disk at $\phi=(2m-1)\pi/2$, $m=1,2,\ldots$ For null geodesics Eq.~\eqref{eq:orbit} becomes, with $u=1/r$,
\begin{equation}
 \left(\frac{du}{d\phi}\right)^2=\frac{b^{-2}-Au^2}{N^2}=(1-a)\,e^{-2su^2}\left(\widetilde b^{-2}-\widetilde Au^2\right).
 \label{eq:ray}
\end{equation}
Since $s/r^2=\sbp\,\Md^2/r^2$, the factor $e^{-2su^2}$ and $\widetilde A$ depend only on $(\kappa,\sbp)$ in units of $\Md$ (Sec.~\ref{sec:parameters}), and the string density enters Eq.~\eqref{eq:ray} only through the overall factor $1-a$. The azimuth swept by a ray of normalized impact parameter $\widetilde b$ is therefore $(1-a)^{-1/2}$ times a function of $\widetilde b/\Md$ that depends only on $(\kappa,\sbp)$ and, for Letelier, is the Schwarzschild azimuth, as for the timelike orbits of Sec.~\ref{sec:precession}. At fixed $(\kappa,\sbp)$ the solid angle deficit leaves $\widetilde b_c$ unchanged (Sec.~\ref{sec:eht}), rescales the deflection angle of an escaping ray by $(1-a)^{-1/2}$ and adds to it the constant $\pi[(1-a)^{-1/2}-1]$. For $(\kappa,\sbp)\neq(0,0)$ the deflection that is rescaled is not the Schwarzschild one but its formal limit $a\to0$ at fixed $(\kappa,\sbp)$, the singular scaling of Sec.~\ref{sec:parameters}. Unlike the shadow radius, which depends only on $A$, the trajectories also depend on the lapse through the factor $e^{-2su^2}$.

Let $n=\phi/2\pi$ be the number of orbits of a ray, with $\phi$ evaluated up to the event horizon for $\widetilde b<\widetilde b_c$ and up to the return to infinity for $\widetilde b>\widetilde b_c$. Following Ref.~\cite{Gralla:2019xty}, rays with $1/4<n<3/4$ cross the disk once (direct emission), rays with $3/4<n<5/4$ cross it twice and form the lensing ring, and rays with $n>5/4$ cross it at least three times and form the photon ring. Rays with $n<1/4$, all of which have $\widetilde b<\widetilde b_c$, fall into the horizon without crossing the disk. The transfer function $r_m(\widetilde b)$ is the radius of the $m$th crossing outside the event horizon. As $\widetilde b\to\widetilde b_c$, $n$ diverges logarithmically and $|\widetilde b-\widetilde b_c|$ decreases by a factor $e^{-\gamma}$ for each additional half orbit~\cite{Johnson:2019ljv}, where $\gamma$ is the angular Lyapunov exponent, defined per half orbit rather than per unit coordinate time,
\begin{equation}
 \gamma=\pi\rph^2\sqrt{-\frac{V''(\rph)}{2N^2(\rph)}},\qquad V=\frac{A}{r^2}.
 \label{eq:lyapunov}
\end{equation}
For Schwarzschild $\gamma=\pi$, for Letelier $\gamma=\pi\sqrt{1-a}$, and in general $\gamma/\sqrt{1-a}$ depends only on $(\kappa,\sbp)$. With Eqs.~\eqref{eq:background_equations} and \eqref{eq:ph-exact}, $\gamma$ is, like $b_c$ in Eq.~\eqref{eq:b-exact}, algebraic in the photon-sphere radius,
\begin{equation}
\gamma^2=\pi^2\left[\frac{2h(\rph)\left(3+4x+2x^2\right)}{3+2x}-(1-a)\right],
\label{eq:lyapunov-algebraic}
\end{equation}
with $x=s/\rph^2$, which for $s=0$ reduces to $\gamma^2=\pi^2(1-a-4a\lambda_1/\rph^2)$. Its relation to the radial tidal component is given in Sec.~\ref{sec:tidal-tensor}.

\begin{figure*}
\centering
\includegraphics[width=\textwidth]{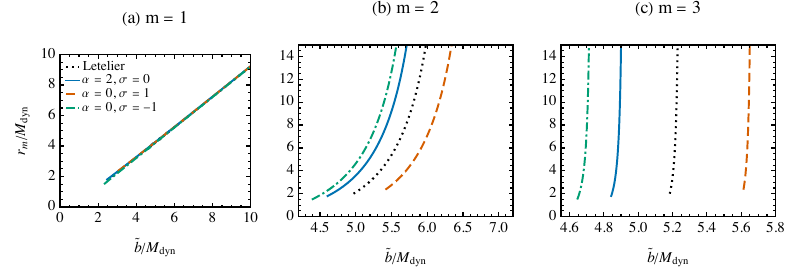}
\caption{Transfer functions $r_m(\widetilde b)$ for the first (a), second (b) and third (c) crossing of the disk, for $a=0.1$: Letelier (black, dotted), single-function branch with $\alpha=2$ (blue, solid), and general branch with $\alpha=0$ and $\sigma=1$ (red, dashed) and $\sigma=-1$ (green, dash-dotted). Radii and the normalized impact parameter $\widetilde b=\sqrt{1-a}\,b$ are in units of $\Md$.}
\label{fig:transfer}
\end{figure*}

Figure~\ref{fig:transfer} shows the first three transfer functions, obtained by integrating Eq.~\eqref{eq:ray} numerically, for $a=0.1$ in the Letelier black hole and in the three black holes of Fig.~\ref{fig:metric}, and Table~\ref{tab:rings} lists the ranges of $\widetilde b$ of the lensing and photon rings, the exponent $\gamma$ and the radius $\widetilde b_{\rm in}$ defined in Sec.~\ref{sec:intensity}. The case $\alpha=0$, $\sigma=1$, i.e., $\sbp=0.81$, lies outside the $2\sigma$ interval of Sgr A* but inside the M87* interval (Table~\ref{tab:eht}); we include it to show the trend with $\sbp$.

\begin{table*}
\caption{Ranges of $\widetilde b$ with $n>3/4$ (lensing and photon rings) and $n>5/4$ (photon ring), exponent $\gamma$ of Eq.~\eqref{eq:lyapunov} and radius $\widetilde b_{\rm in}$ of the inner shadow, for $a=0.1$; Schwarzschild ($a=0$) is included for reference. Lengths in units of $\Md$.}
\label{tab:rings}
\begin{ruledtabular}
\begin{tabular}{lcccccc}
Case & $(\kappa,\sbp)$ & $\widetilde b_c$ & $n>3/4$ & $n>5/4$ & $\gamma$ & $\widetilde b_{\rm in}$\\
\hline
Schwarzschild & $(0,0)$ & $5.196$ & $[5.015,6.168]$ & $[5.188,5.228]$ & $3.142$ & $2.848$\\
Letelier & $(0,0)$ & $5.196$ & $[4.969,6.541]$ & $[5.184,5.244]$ & $2.980$ & $2.727$\\
$\alpha=2$, $\sigma=0$ & $(0.36,0)$ & $4.859$ & $[4.607,6.267]$ & $[4.843,4.916]$ & $2.834$ & $2.469$\\
$\alpha=0$, $\sigma=1$ & $(0,0.81)$ & $5.623$ & $[5.414,6.913]$ & $[5.613,5.664]$ & $3.119$ & $3.036$\\
$\alpha=0$, $\sigma=-1$ & $(0,-0.81)$ & $4.665$ & $[4.386,6.120]$ & $[4.644,4.730]$ & $2.718$ & $2.301$\\
\end{tabular}
\end{ruledtabular}
\end{table*}

The direct transfer functions have slope close to one and differ appreciably only near the horizon. The lensing and photon rings map the whole disk outside the horizon into narrow annuli near $\widetilde b_c$, and their positions follow the shadow size, which grows with $\sbp$ and decreases with $\kappa$. Their widths do not simply scale with $\widetilde b_c$: relative to $\widetilde b_c$, both rings widen in the order $\sigma=1$, Letelier, $\alpha=2$, $\sigma=-1$, that is, as $\gamma$ decreases (Table~\ref{tab:rings}). Near $\widetilde b_c$ the azimuth behaves as $\phi\simeq-(\pi/\gamma)\ln|\widetilde b/\widetilde b_c-1|$, so a smaller $\gamma$ gives a larger coefficient of the logarithmic divergence, and a given number of orbits is reached farther from $\widetilde b_c$. The solid angle deficit acts in the same direction: Letelier and Schwarzschild have the same $\widetilde b_c$, but at $a=0.1$ the factor $(1-a)^{-1/2}$ widens the lensing and photon rings by $36\%$ and $50\%$.

\subsection{Emission profiles, observed intensity and images}
\label{sec:intensity}

As in Ref.~\cite{Gralla:2019xty}, we assume that the disk emits isotropically in the rest frame of static observers, with a specific intensity that depends only on the radius, and neglect absorption. The frequency ratio between a static emitter at $r$ and a distant observer is $\sqrt{\widetilde A(r)}$, since $\widetilde A\to1$ at infinity; the factor $1-a$ in $A$ belongs to the normalization of time and does not redshift the light. Since $I_\nu/\nu^3$ is conserved along rays, the frequency-integrated intensity observed at $\widetilde b$ is
\begin{equation}
 I_{\rm obs}(\widetilde b)=\sum_m\widetilde A^2(r_m)\,I_{\rm em}(r_m),\qquad r_m=r_m(\widetilde b),
 \label{eq:Iobs}
\end{equation}
where the sum runs over the crossings outside the event horizon. For the figures and the intensity and flux diagnostics below, we keep $m\leq3$ and denote this sum by $I_{\rm obs}^{(\leq3)}$. Each further order occupies a range in $\widetilde b$ narrower by a factor of order $e^{-\gamma}$, and the third crossings carry less than $1\%$ of the flux. This narrowing suppresses the contribution of high orders to integrated fluxes. At the critical impact parameter, however, the number of crossings grows logarithmically and their radii approach $\rph$. The adopted profiles have nonzero emissivity there, so the untruncated, perfectly resolved intensity diverges logarithmically~\cite{Gralla:2019xty}. Peak and peak-normalized intensities below are diagnostics of the three-crossing model. Predicting a peak brightness at a specified observational resolution requires the angular response and a convergence check in the number of crossings.

For the emission we use the profile based on Johnson's SU distribution~\cite{Gralla:2020srx,daSilva:2023jxa},
\begin{equation}
 I_{\rm em}(r)=\mathcal N\,\frac{\exp\left\{-\frac12\left[\gamma_{\rm em}+\operatorname{arcsinh}\left(\frac{r-\mu}{\varsigma}\right)\right]^2\right\}}{\sqrt{(r-\mu)^2+\varsigma^2}},
 \label{eq:profiles}
\end{equation}
where $\mu$ sets the location of the profile, $\varsigma$ its width and $\gamma_{\rm em}$ its asymmetry, and $\mathcal N$ is fixed by $\max I_{\rm em}=I_0$. We take $\gamma_{\rm em}=-2$ and $\varsigma=\Md/4$, for which the maximum lies at $r\simeq\mu+0.37\Md$, and three locations: $\mu=r_{\rm ISCO}$, $\mu=\rph$ and $\mu=r_+$, i.e., disks whose emission is concentrated at progressively smaller radii. The profile is not truncated; the region $r<r_+$ does not contribute because only crossings outside the horizon enter Eq.~\eqref{eq:Iobs}. Since $\varsigma$ and $\mu$ are given in units of $\Md$, the profiles for the Letelier black hole coincide with the Schwarzschild ones, and differences between the black holes come from the geometry and from the positions of $r_{\rm ISCO}$, $\rph$ and $r_+$.

\begin{figure*}
\centering
\includegraphics[width=0.85\textwidth]{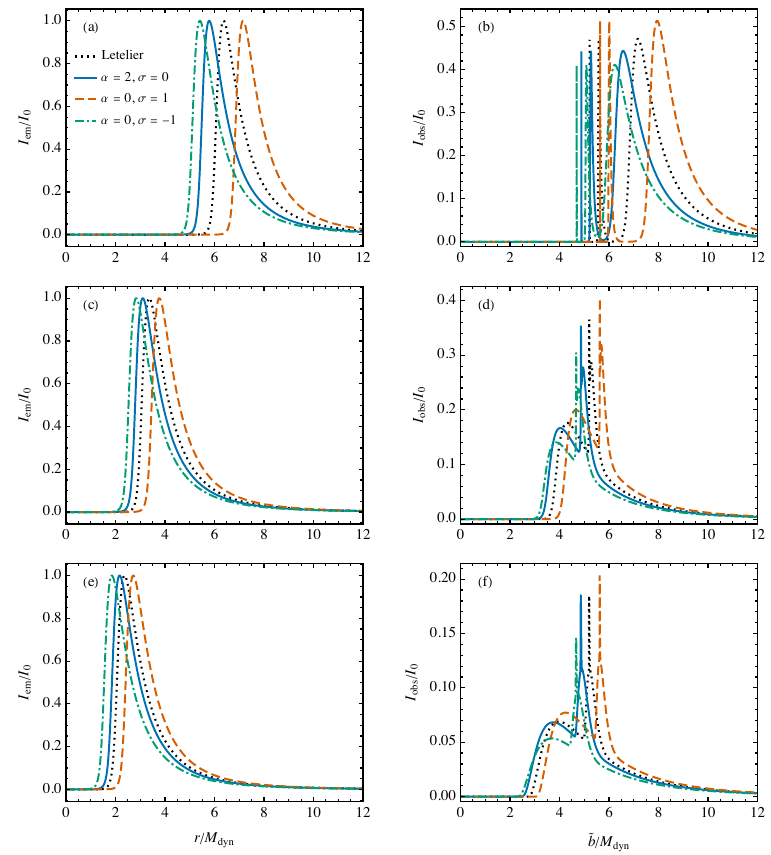}
\caption{Emission profiles (left) and observed intensity summed through the third disk crossing (right) for a face-on thin disk, for the black holes of Fig.~\ref{fig:transfer}, with the same colors and line styles, Eqs.~\eqref{eq:Iobs} and \eqref{eq:profiles}: profile centered at the ISCO (a), (b), at the photon sphere (c), (d) and at the event horizon (e), (f).}
\label{fig:intensity}
\end{figure*}

Figure~\ref{fig:intensity} shows the emission profiles and the three-crossing observed intensity. For the profile centered at the ISCO the direct image peaks well outside $\widetilde b_c$, and the lensing ring appears inside it as a separate narrow peak near $\widetilde b_c$, with the photon ring on its inner side. Taken separately, the direct and the lensed contributions reach the same maximum, since both contain the image of the radius where $\widetilde A^2I_{\rm em}$ is largest, the lensed one over a much smaller range of $\widetilde b$; the maximum of the total intensity also depends on how the contributions overlap. For the profiles centered at the photon sphere and at the horizon the direct emission extends inside the shadow and the three contributions overlap near $\widetilde b_c$, where the rings produce a narrow spike on top of the direct image. For any profile $I_{\rm obs}$ vanishes for $\widetilde b<\widetilde b_{\rm in}$, where the direct ray meets the disk at the horizon; this dark region is the inner shadow of Ref.~\cite{Chael:2021rjo}, and for the profile centered at the horizon it is bounded by the direct emission. In all cases the direct emission dominates the flux $\int_0^\infty I_{\rm obs}\,\widetilde b\,d\widetilde b$, which we evaluate up to $\widetilde b=120\Md$. The second crossings, which form the lensing ring, contribute $3.7$--$5.2\%$ for the profile centered at the ISCO, $8.5$--$9.9\%$ for the one at the photon sphere and $9.2$--$10.2\%$ for the one at the horizon, and the third crossings at most $0.61\%$. The fraction of the third crossings, and for the first two profiles also that of the second, grows as $\gamma$ decreases, from $\sigma=1$ to Letelier, $\alpha=2$ and $\sigma=-1$.

For the profiles and black holes considered here, the total flux approximately follows the size of the image; this is not a general property, and on the shadow-blind line the flux changes at practically fixed shadow size (Sec.~\ref{sec:disk}). Relative to Letelier, it is $11$--$16\%$ larger for $\sigma=1$ and $17$--$18\%$ smaller for $\sigma=-1$, close to $(\widetilde b_c/\widetilde b_c^{\,\rm L})^2=1.17$ and $0.81$, and it is $3$--$10\%$ smaller for $\alpha=2$, for which this ratio is $0.87$.

\begin{figure*}
\centering
\includegraphics[width=\textwidth]{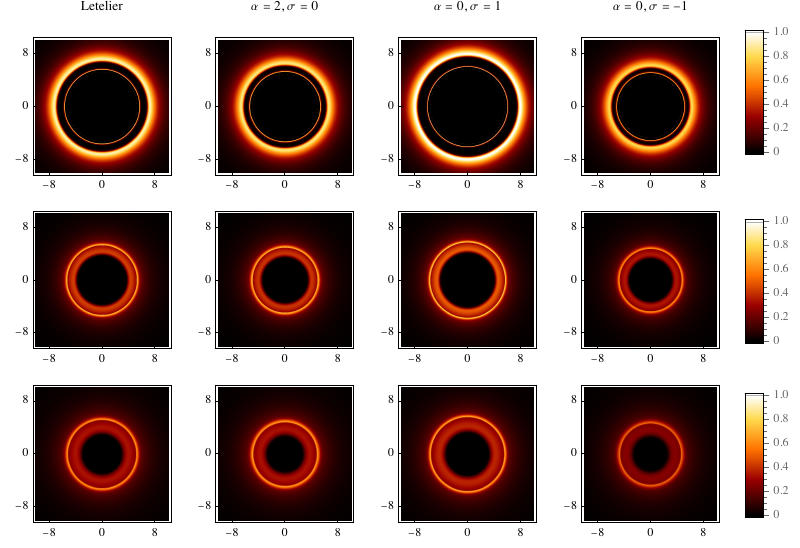}
\caption{Images of the thin disk viewed face-on for the profiles of Fig.~\ref{fig:intensity}, centered at the ISCO (top), at the photon sphere (middle) and at the event horizon (bottom). Columns correspond to the black holes of Fig.~\ref{fig:transfer}. The images use the first three crossings and pixels of $0.033\Md$. Each row is normalized to the largest $I_{\rm obs}^{(\leq3)}$ among the four configurations. The axes are in units of $\Md$.}
\label{fig:images}
\end{figure*}

Figure~\ref{fig:images} shows the corresponding images, obtained by rotating $I_{\rm obs}(\widetilde b)$ about the line of sight with pixels smaller than the widths of the photon rings in Table~\ref{tab:rings}. Refining the sampling in $\widetilde b$ or the pixels, or doubling the upper limit of the flux integral, changes the flux fractions above by less than $0.02$ percentage points and the maxima and integrated intensities of the images by less than $0.1\%$. Each row is normalized to the largest value of $I_{\rm obs}(\widetilde b)$ among the four black holes, so that brightness can be compared along a row. The lensing and photon rings appear as thin bright rings close to $\widetilde b_c$, to which the images of successive orders converge, separated from the direct image by a low-intensity gap for the profile centered at the ISCO and superposed on it for the other two. Their limiting radius is set by the shadow size constrained in Sec.~\ref{sec:eht}, whereas the inner shadow and the ring widths depend on the trajectories near the horizon and near the photon sphere. Letelier and Schwarzschild, for instance, have the same $\widetilde b_c$, but $\widetilde b_{\rm in}/\widetilde b_c=0.525$ for Letelier at $a=0.1$ and $0.548$ for Schwarzschild. Black holes with the same shadow size and different lapse are compared in Sec.~\ref{sec:disk}.

\section{Tidal forces and geodesic deviation}
\label{sec:tidal}

The tidal tensor measured by an observer with four-velocity $u$ is the projection of the Riemann tensor on an orthonormal frame $\{e_{\hat a}\}$ with $e_{\hat 0}=u$~\cite{10.1093/oso/9780198862024.001.0001,hobson2006}. With the curvature convention stated above,
\begin{equation}
 \mathcal E_{\hat i\hat j}=R_{\hat i\hat0\hat j\hat0}=R_{\mu\nu\rho\sigma}\,e_{\hat i}{}^{\mu}u^{\nu}e_{\hat j}{}^{\rho}u^{\sigma},\qquad \frac{D^2\xi^{\hat i}}{d\tau^2}=-\mathcal E^{\hat i}{}_{\hat j}\xi^{\hat j},
 \label{eq:tidal}
\end{equation}
where $\xi^{\hat i}$ are the frame components of the separation vector, and the deviation equation holds along a timelike geodesic with the frame parallel transported. Negative eigenvalues of $\mathcal E$ correspond to stretching and positive eigenvalues to compression. Since $\mathcal E$ depends on $u$, tidal comparisons specify the observer. We consider radial infall in a parallel-transported frame~\cite{Crispino2016Tidal,LimaJunior2022Tidal}, static observers~\cite{Silva:2026roche} and circular geodesics~\cite{Ishii:2005xq,Silva:2025hwl}, with radial infall from rest at fixed $r_b/M$ as the reference trajectory.

\subsection{Tidal tensor for radial infall}
\label{sec:tidal-tensor}

For the metric~\eqref{eq:metric}, a radially infalling observer with conserved energy $E$ has $\dot t=E/A$ and $N^2\dot r^2=E^2-A$ by Eqs.~\eqref{eq:constants} and~\eqref{eq:geodesic}. An orthonormal frame parallel transported along its geodesic is
\begin{align}
 e_{\hat 0}&=\frac{E}{A}\,\partial_t-\frac{\sqrt{E^2-A}}{N}\,\partial_r,\quad
 e_{\hat r}=-\frac{\sqrt{E^2-A}}{A}\,\partial_t+\frac{E}{N}\,\partial_r,\nonumber\\
 e_{\hat\theta}&=\frac{1}{r}\,\partial_\theta,\quad
 e_{\hat\phi}=\frac{1}{r\sin\theta}\,\partial_\phi ,
 \label{eq:infall-frame}
\end{align}
which reduces to the frame of Ref.~\cite{Silva:2025hwl} for $N=1$. In this frame the nonvanishing components of the tidal tensor are
\begin{align}
 \Er&=\frac{2AFA''+AA'F'-F(A')^2}{4A^2},\label{eq:tidal-derivatives-r}\\
 \Et&=\mathcal E_{\hat\phi\hat\phi}=\frac{F'}{2r}+\frac{E^2F}{2rA}\left(\frac{A'}A-\frac{F'}F\right).
 \label{eq:tidal-derivatives}
\end{align}
The radial component is invariant under radial boosts. The angular components depend on the observer's energy when $N'\ne0$: with $A=N^2F$, the last bracket equals $2N'/N=-4s/r^3$. For a single-function metric, $\Er=A''/2$ and $\Et=A'/(2r)$ do not depend on $E$, as in the Letelier--Alencar geometry~\cite{Silva:2025hwl}. Using Eq.~\eqref{eq:background_equations} to eliminate the derivatives of $F$, both components become algebraic in $F$,
\begin{align}
 \Er&=\frac{1}{r^2}\left[\left(1+\frac{4s}{r^2}\right)F-\left(1+\frac{2s}{r^2}\right)(1-a)\right]\nonumber\\
 &\quad+\frac{4a\lambda_1}{r^4}\left(1+\frac{s}{r^2}\right),\\
 \Et&=\frac{1}{2r^2}\left[1-a-\frac{2a\lambda_1}{r^2}-\left(1-\frac{2s}{r^2}\right)F\right]\nonumber\\
 &\quad-\frac{2sE^2}{r^4}e^{-2s/r^2}.
 \label{eq:tidal-algebraic}
\end{align}
For $s=0$ these reduce to $\Er=-2M/r^3+6a\lambda_1/r^4$ and $\Et=M/r^3-2a\lambda_1/r^4$, the Reissner--Nordstr\"om form~\cite{Crispino2016Tidal} with $Q^2\to2a\lambda_1$. In particular, at fixed $M$ the Letelier tidal tensor coincides with the Schwarzschild one as a function of areal radius, and the string density enters through the horizon location. Observers crossing the same radius with different energies therefore measure different angular components (Sec.~\ref{sec:static}); the energies for release from rest are given in Sec.~\ref{sec:infall}. To first order in $s$ at fixed $M$, Eq.~\eqref{eq:weak} gives
\begin{align}
 \Er&=-\frac{2M}{r^3}+\frac{6a\lambda_1}{r^4}-s\left(\frac{6M}{r^5}-\frac{32a\lambda_1}{3r^6}\right),\\
 \Et&=\frac{M}{r^3}-\frac{2a\lambda_1}{r^4}\nonumber\\
 &\quad+s\left[\frac{2(1-a-E^2)}{r^4}-\frac{3M}{r^5}+\frac{8a\lambda_1}{3r^6}\right].
 \label{eq:tidal-linear}
\end{align}
For infall from rest at infinity the inverse-quartic term in $s$ cancels.

Because the radial component is the same for every radially moving observer, it also fixes the instability of the photon orbit. At the photon sphere, where $rA'=2A$, Eq.~\eqref{eq:tidal-derivatives-r} gives
\begin{equation}
 \gamma=\pi\sqrt{\frac{\rph F'(\rph)}{2}-\rph^2\,\Er(\rph)},
 \label{eq:lyapunov-tidal}
\end{equation}
where $\gamma$ is the exponent~\eqref{eq:lyapunov}, so the widths of the rings in Sec.~\ref{sec:rays} are tied to the radial tidal component at the photon sphere.

\subsection{Static observers}
\label{sec:static}

For comparison with free fall we consider observers held at fixed $r$ outside the horizon. Their frame is Eq.~\eqref{eq:infall-frame} at a turning point, $E^2=A(r)$,
\begin{equation}
 e^{(\mathrm{st})}_{\hat 0}=\frac{1}{\sqrt{A}}\,\partial_t,\qquad
 e^{(\mathrm{st})}_{\hat r}=\sqrt{F}\,\partial_r,
 \label{eq:static-frame}
\end{equation}
with the same angular legs, and the infalling frame follows from it by a radial boost, $e_{\hat 0}=\gamma\,(e^{(\mathrm{st})}_{\hat 0}-v\,e^{(\mathrm{st})}_{\hat r})$, with $\gamma=E/\sqrt{A}$ and speed $v=\sqrt{1-A/E^2}$ relative to the static observer at the same radius. The static worldlines are not geodesics; by Eq.~\eqref{eq:logA}, their proper acceleration is radial, with frame component
\begin{equation}
 g(r)=\frac{\sqrt{F}\,A'}{2A}=\frac{h-\left(1+2s/r^2\right)F}{2r\sqrt{F}},
 \label{eq:static-acc}
\end{equation}
where $h$ is defined in Sec.~\ref{sec:energy}; the acceleration points outward where $A'>0$, i.e., $g>0$. At a nondegenerate horizon $g$ diverges, so the static frame is a reference rather than an astrophysical trajectory~\cite{Silva:2026roche}. At a degenerate horizon $h(r_{\rm e})=0$ and $F\simeq(1-a)(r-r_{\rm e})^2/r_{\rm e}^2$ (Sec.~\ref{sec:horizons}), so that $g$ tends to the finite value $\sqrt{1-a}/r_{\rm e}$. In this frame $\mathcal{E}_{\hat i\hat j}$ gives the relative acceleration of free particles momentarily at rest next to the static observer, and hence the tidal part of the stresses in a small body held at rest; the stresses transmitted by the forces that support the body add to it.

The static tidal tensor follows from Eq.~\eqref{eq:tidal-derivatives} with $E^2=A$. The radial component, invariant under radial boosts, is unchanged, so the inversion results of Sec.~\ref{sec:inversions} apply equally to static bodies. The angular component becomes
\begin{equation}
 \Et^{(\mathrm{st})}=\frac{FA'}{2rA}
 =\frac{1}{2r^2}\left[h-\left(1+\frac{2s}{r^2}\right)F\right]
 =\frac{\sqrt{F}}{r}\,g(r).
 \label{eq:static-angular}
\end{equation}
It is proportional to the proper acceleration and changes sign only at an extremum of $A$, where $(1+2s/r^2)F=h$, a condition that differs from the photon-sphere condition~\eqref{eq:ph-exact} only in the coefficient of $F$. Since $\Et^{(\mathrm{st})}$ tends to the surface-gravity term $F'(r_+)/(2r_+)>0$ of Eq.~\eqref{eq:tidal-horizon} at a nondegenerate horizon and to $M/r^3$ at large $r$, a sign change in the exterior would require $A$ to have both a local maximum and a local minimum there. For $s=0$, $A$ has at most one extremum, at $r=2a\lambda_1/M=\kappa\,\Md$ for $\lambda_1>0$, inside the event horizon as in the Reissner--Nordstr\"om geometry, so a static body is compressed in the transverse directions throughout the exterior. With the full metric we found $A'>0$ throughout the exterior of all the black holes examined, with $-1\leq\kappa\leq1.5$ and $\sbp\leq1.5$, so the same holds for $s\neq0$ in this range.

Comparing Eqs.~\eqref{eq:tidal-algebraic} and~\eqref{eq:static-angular}, a radially moving observer measures
\begin{equation}
 \Et=\Et^{(\mathrm{st})}-\frac{2s}{r^4}\,e^{-2s/r^2}\left[E^2-A(r)\right]
 =\Et^{(\mathrm{st})}-\frac{2s}{r^4}\,F\,\gamma^2v^2.
 \label{eq:static-vs-infall}
\end{equation}
The two angular components agree for $s=0$, as for every single-function metric, and where $v=0$. At the same radius the radial boost decreases the signed angular tidal eigenvalue for $s>0$ and increases it for $s<0$, by an amount that grows with $\gamma^2v^2$. Where the static angular eigenvalue is positive, a decrease weakens compression until the eigenvalue reaches zero, beyond which it gives transverse stretching. For $a=0.1$ and $\alpha=0$, the exterior static limit of $r^3\Et/M$ as $r\to r_+^+$ and the horizon-crossing value for infall from rest at infinity are $1.18$ and $0.66$, respectively, for $\sigma=1$, and $0.74$ and $3.01$ for $\sigma=-1$.

\subsection{Circular observers}
\label{sec:circular}

An observer on a circular geodesic moves with the speed $v$ of Sec.~\ref{sec:kepler} relative to the static observer, along $e_{\hat\phi}$. Its frame is the static frame~\eqref{eq:static-frame} boosted in the $\phi$ direction,
\begin{equation}
 e^{(\mathrm{c})}_{\hat 0}=\gamma\left(e^{(\mathrm{st})}_{\hat 0}+v\,e_{\hat\phi}\right),\quad
 e^{(\mathrm{c})}_{\hat\phi}=\gamma\left(v\,e^{(\mathrm{st})}_{\hat 0}+e_{\hat\phi}\right),
 \label{eq:circular-frame}
\end{equation}
with $e^{(\mathrm{st})}_{\hat r}$ and $e_{\hat\theta}$ unchanged. The tidal tensor is diagonal in this frame, and the component in the plane of the boost keeps its static value,
\begin{align}
 \mathcal E^{(\mathrm{c})}_{\hat r\hat r}&=\gamma^2\left[\Er-\frac{v^2F'}{2r}\right],\qquad
 \mathcal E^{(\mathrm{c})}_{\hat\phi\hat\phi}=\Et^{(\mathrm{st})},\nonumber\\
 \mathcal E^{(\mathrm{c})}_{\hat\theta\hat\theta}&=\gamma^2\left[\Et^{(\mathrm{st})}+\frac{v^2(1-F)}{r^2}\right],
 \label{eq:tidal-circular}
\end{align}
where the terms in $v^2$ are the spatial curvature components $R_{\hat r\hat\phi\hat r\hat\phi}$ and $R_{\hat\theta\hat\phi\hat\theta\hat\phi}$, and $F'$ follows from Eq.~\eqref{eq:background_equations}. These reduce to the Schwarzschild values for $a=s=\lambda_1=0$~\cite{Silva:2025hwl}. The frame~\eqref{eq:circular-frame} rotates with respect to a parallel-transported one, which adds Coriolis-type terms to the deviation equation~\cite{Silva:2025hwl}, but the components~\eqref{eq:tidal-circular} are the eigenvalues of $\mathcal E$ and do not depend on this rotation.

Since $\gamma$ diverges at the photon sphere, the components are defined only for $r>\rph$. For $-1\leq\kappa\leq1.5$ and $\sbp\leq1.5$ no component changes sign outside the photon sphere, as in the Letelier--Alencar geometry. At the ISCO, eliminating $A''$ with the condition of Sec.~\ref{sec:kepler} cancels the terms in $F'$ and gives, for every metric of the form~\eqref{eq:metric},
\begin{equation}
 \mathcal E^{(\mathrm{c})}_{\hat r\hat r}=-3\,\Et^{(\mathrm{st})}\qquad(r=r_{\rm ISCO}).
 \label{eq:tidal-isco}
\end{equation}
The comparison on the shadow-blind line is made in Sec.~\ref{sec:fixedM} and Fig.~\ref{fig:circular}.

\subsection{Horizon values and sign inversions}
\label{sec:inversions}

At the outer horizon Eq.~\eqref{eq:tidal-algebraic} gives, with $x_+\equiv s/r_+^2$,
\begin{align}
 \Er(r_+)&=-\frac{(1-a)(1+2x_+)}{r_+^2}+\frac{4a\lambda_1(1+x_+)}{r_+^4}, \label{eq:tidal-horizon-r}\\
 \Et(r_+)&=\frac{F'(r_+)}{2r_+}-\frac{2x_+E^2}{r_+^2}e^{-2x_+}.
 \label{eq:tidal-horizon}
\end{align}
Here $F'(r_+)$ is given by Eq.~\eqref{eq:horizon_derivative}. The first term of the angular component is proportional to the surface gravity and vanishes for a degenerate horizon.

\begin{figure}
\includegraphics[width=\columnwidth]{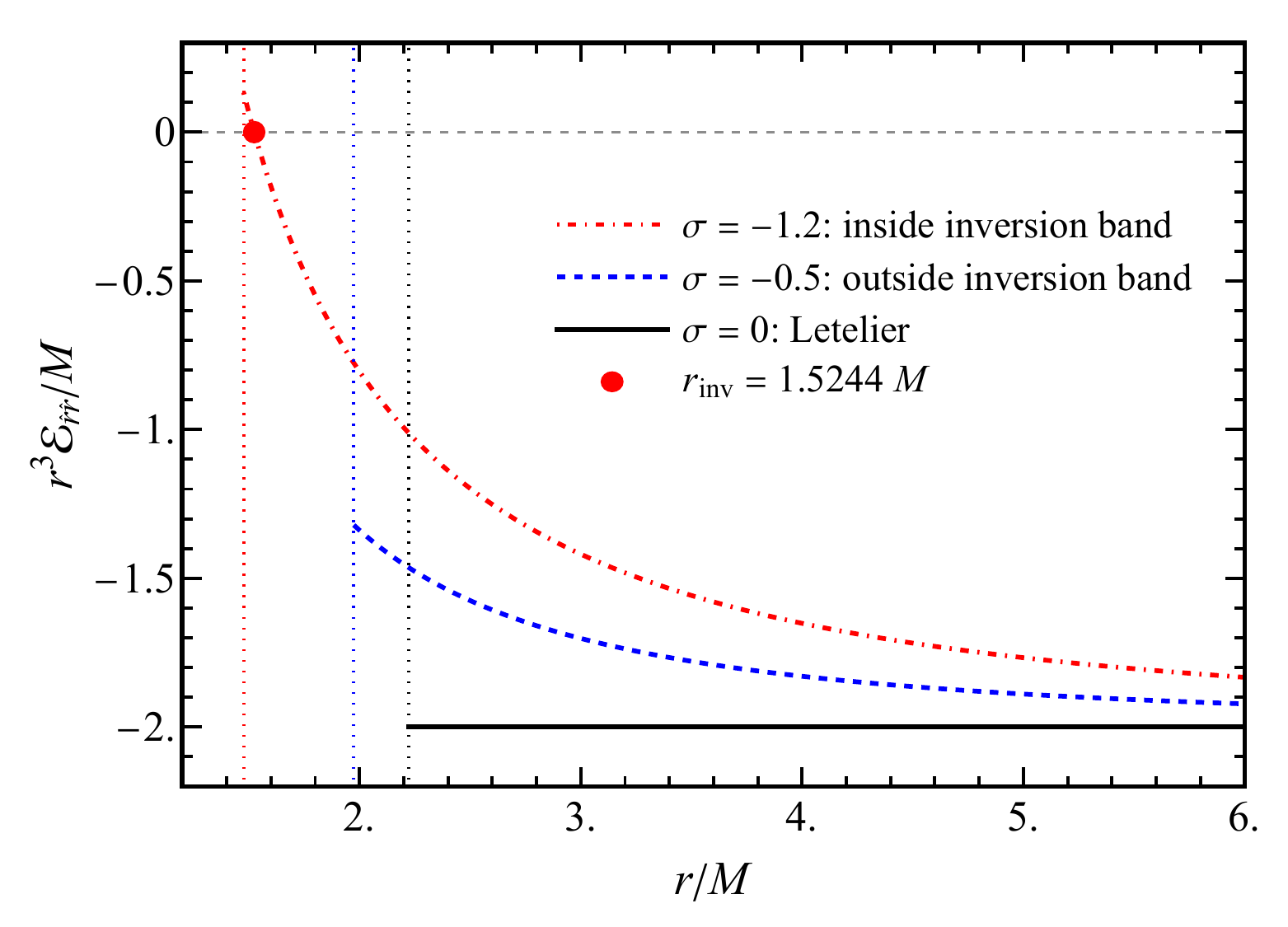}
\caption{Radial tidal component $r^3\mathcal{E}_{\hat r\hat r}/M$ as a function of $r/M$ for $a=0.1$ and $\lambda_1=0$. The case $\sigma=-1.2$ (dot-dashed) lies inside the window $\sigma_{\min}<\sigma<\sigma_{\rm inv}$
($-1.572<\sigma<-1.155$ for $a=0.1$), $\sigma=-0.5$ (dashed) lies outside it, and $\sigma=0$ (solid) is the Letelier black hole. Vertical dotted lines mark the event horizons, and the filled circle marks the zero of $\mathcal{E}_{\hat r\hat r}$ at $r_{\rm inv}=1.5244M$, outside the horizon $r_+=1.4766M$. The radial component does not depend on the energy of the observer.}
\label{fig:radial-tidal}
\end{figure}

For $\lambda_1=0$ the first term of Eq.~\eqref{eq:tidal-horizon} is $(1-a)/(2r_+^2)$ and, since $4xe^{-2x}\leq2/e$, the angular tidal force at the horizon is compressive for every $\sigma$ provided $E^2<(e/2)(1-a)$. This includes observers released from rest in the cases examined, for which $A<1-a$ throughout the exterior. The radial component at the horizon changes sign at $r_+^2=-2s$. Combining this with the horizon equation~\eqref{eq:horizon}, the radial component is compressive at the horizon if and only if $\sigma_{\min}<\sigma<\sigma_{\mathrm{inv}}$, with
\begin{equation}
 \sigma_{\mathrm{inv}}(1-a)^2=-\frac{4e}{[\sqrt2+\sqrt{\pi e}\operatorname{erf}(1/\sqrt2)]^2}\simeq-0.9355,
 \label{eq:inversion-threshold}
\end{equation}
and $\sigma_{\min}(1-a)^2=-4/\pi\simeq-1.2732$ (Eq.~\eqref{eq:sigma-min}). In this window radial stretching turns into compression outside the horizon. For $a=0.1$ the window is $-1.572<\sigma<-1.155$; for $\sigma=-1.2$, for instance, $r_+=1.4766M$ and $\Er$ vanishes at $r=1.5244M$ (Fig.~\ref{fig:radial-tidal}). Between $r_+$ and this radius the radial component is compressive, with $r_+^3\Er/M\simeq 0.13$ at the horizon, whereas for $\sigma=-0.5$, outside the window, it remains negative down to the horizon, as in the Letelier geometry. In the parameter range examined numerically we found no other sign change of $\Er$ in the exterior for $\lambda_1=0$, and none of $\Et$ for $E^2=1-a$. In the Letelier--Alencar geometry the corresponding inversions were located numerically for selected parameters~\cite{Silva:2025hwl}; here the algebraic form of the tidal tensor gives the thresholds in closed form.

\begin{figure}
\includegraphics[width=\columnwidth]{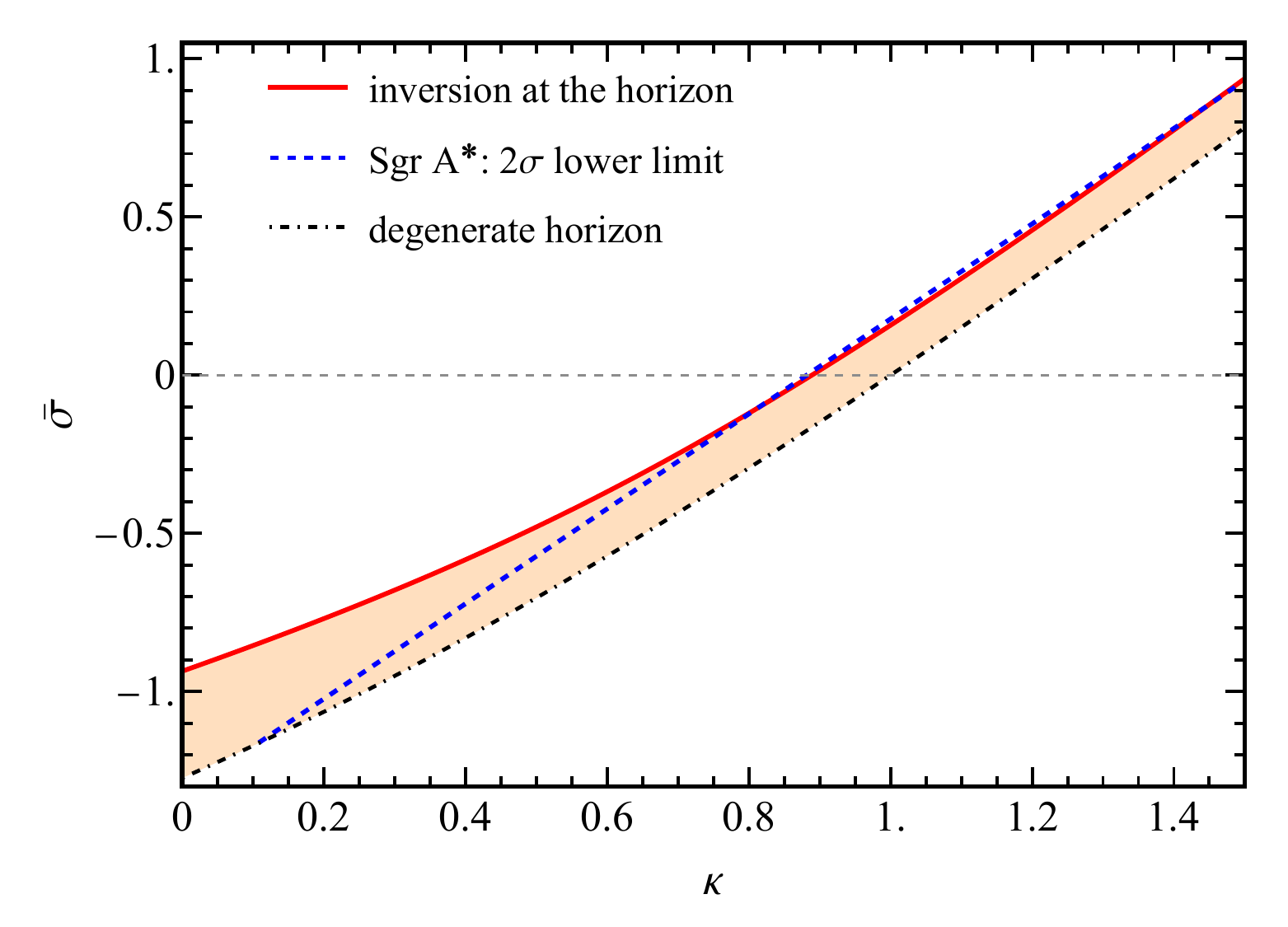}
\caption{Radial tidal inversion in the $(\kappa,\bar\sigma)$ plane. In the shaded region, between the dash-dotted extremality boundary and the solid curve (Eq.~\eqref{eq:inversion-curve}), the radial tidal component is compressive at the horizon and changes sign outside it. The extremal boundary is included for $\kappa>0$. At $\kappa=0$ its endpoint is excluded because the horizon reaches the center. The dashed curve shows the lower $2\sigma$ limit from the shadow of Sgr~A$^*$, with the allowed region above it; it crosses the inversion curve at $\kappa\simeq 0.81$ and $\kappa\simeq 1.45$.}
\label{fig:inversion}
\end{figure}

For $\lambda_1\neq0$, the condition $\Er(r_+)=0$ in Eq.~\eqref{eq:tidal-horizon-r} becomes, in the variables~\eqref{eq:kappa},
\begin{equation}
 \left(\frac{r_+}{\Md}\right)^2=\kappa-\sbp+\sqrt{\kappa^2+\sbp^2},
 \label{eq:inversion-curve}
\end{equation}
where the displayed root is the one that gives the inversion curve in the range examined, for either sign of $\kappa$. Together with the horizon equation it defines a curve $\sbp_{\mathrm{inv}}(\kappa)$. It starts at $\sbp_{\mathrm{inv}}(0)=-0.9355$, passes through the Reissner--Nordstr\"om point $\kappa=8/9$, $\sbp=0$~\cite{Crispino2016Tidal}, and continues to $\sbp>0$. The radial component is compressive at the horizon and changes sign outside it in the band
\begin{equation}
 \sbp_{\mathrm{ext}}(\kappa)\leq\sbp<\sbp_{\mathrm{inv}}(\kappa),
 \label{eq:inversion-band}
\end{equation}
bounded from below by the curve of degenerate horizons (Sec.~\ref{sec:horizons}), which belongs to it for $\kappa>0$: at a degenerate horizon $h(r_{\rm e})=0$ and Eq.~\eqref{eq:tidal-horizon-r} gives $\Er(r_{\rm e})=(1-a)/r_{\rm e}^2>0$, so the radial component is compressive there and, being negative at large $r$, changes sign in the exterior. At $\kappa=0$ the lower edge is $\sbp=-4/\pi$, where the horizon reaches the center, and is excluded. The band is shown in Fig.~\ref{fig:inversion}. For $0\leq\kappa\leq1.5$, including the extremal black holes, we found exactly one zero of $\Er$ in the exterior inside the band and none outside it. Along the band the zero of $\Er$ lies at $r<0.77\,\rph$, so the inversion occurs only where no circular orbits exist and is not seen by the circular observers of Sec.~\ref{sec:circular}. Inversions also occur for $\kappa<0$, where the band lies between $\sbp_{\mathrm{inv}}(\kappa)$ and the curve $K=0$, Eq.~\eqref{eq:lobe}, on which the horizon reaches the center and which is excluded. For $-1\leq\kappa\leq-0.25$ it again contains exactly one zero of $\Er$ in the exterior, inside the photon sphere, and lies at larger shadow sizes, $4.40\lesssim\ShadowRatio\lesssim5.13$, inside the $2\sigma$ interval of Sgr A* and, for $\kappa\lesssim-0.5$, almost entirely inside the $1\sigma$ one. Figure~\ref{fig:inversion} shows the range $\kappa\geq0$.

For $\kappa\geq0$ the band lies close to the lower limits on the shadow size. Since $\ShadowRatio$ increases with $\sbp$ at fixed $\kappa$, within the band it is largest on the upper edge $\sbp_{\mathrm{inv}}(\kappa)$, where it decreases from $4.57$ at $\kappa=0$ to a minimum of about $4.19$ at $\kappa\simeq1.10$; there the inversion curve runs approximately parallel to the shadow-blind line~\eqref{eq:blind}. The band is therefore outside the $1\sigma$ interval of Sgr~A$^*$ except for $\kappa\lesssim0.03$, and at $2\sigma$ it is entirely excluded between $\kappa\simeq0.81$ and $\kappa\simeq1.45$, where its upper edge lies below $\ShadowRatio=4.21$ (Fig.~\ref{fig:inversion}).

\subsection{Jacobi fields for infall from rest}
\label{sec:jacobi}

The frame components of the deviation vector obey $\ddot\xi^{\hat i}=-\mathcal E_{\hat i\hat i}\xi^{\hat i}$ (no sum over $\hat i$). Following Ref.~\cite{Crispino2016Tidal}, we consider two sets of initial data at the release point $r_b$: $\xi(r_b)=\xi_b$ with $\dot\xi(r_b)=0$ (IC1), and $\xi(r_b)=0$ with $\dot\xi(r_b)=\dot\xi_b$ (IC2). With Eq.~\eqref{eq:infall}, three of the four solutions can be written directly in terms of the metric functions for metrics of the form~\eqref{eq:metric} for which the specified inward release is possible,
\begin{align}
 \xi^{\hat\theta}_{\mathrm I}&=\xi_b\frac{r}{r_b},\label{eq:jacobi}\\
 \xi^{\hat\theta}_{\mathrm{II}}&=\dot\xi_b\,r_br\int_r^{r_b}\frac{N(u)\,du}{u^2\sqrt{A(r_b)-A(u)}},\\
 \xi^{\hat r}_{\mathrm{II}}&=\dot\xi_b\frac{2N(r_b)}{A'(r_b)}\sqrt{A(r_b)-A(r)}.
\end{align}
The last expression assumes $A'(r_b)>0$ for a nontrivial inward release from rest. The first expresses the fact that radial geodesics released together from the same radius remain at a common radius, so their transverse separation scales with $r$. The third is proportional to the projection of the static Killing field on the radial leg of the frame; its radial dependence is fixed by $A$ and its initial normalization contains $N(r_b)$. Since the deviation equation has no first-derivative term, its Wronskian is constant, and the radial solution with IC1 follows from $\xi^{\hat r}_{\mathrm{II}}$ by reduction of order,
\begin{equation}
 \xi^{\hat r}_{\mathrm I}=\frac{\xi_b}{G(r_b)}\left[G(r)+f(r)\int_r^{r_b}\frac{G'(u)}{f(u)}\,du\right],
 \label{eq:jacobi-IC1}
\end{equation}
with $G\equiv N/A'$ and $f\equiv\sqrt{A(r_b)-A(r)}$. It holds while $A'>0$ between $r$ and $r_b$, as in the exterior of all the black holes examined (Sec.~\ref{sec:static}); the integrand has an integrable singularity at $u=r_b$, and both quadratures are elementary on the single-function branch~\eqref{eq:single}. We have checked Eq.~\eqref{eq:jacobi-IC1} against a direct integration of the deviation equation in proper time. These expressions also apply to the Letelier--Alencar geometry under the same trajectory conditions, for which the deviation vector was obtained in Ref.~\cite{Silva:2025hwl} from integral expressions evaluated numerically.

The tidal tensor sets the local relative acceleration, whereas the Jacobi fields give the accumulated separation of free particles. For $a=0.1$, release from rest at $r_b=10M$, $\alpha=0$ and $\sigma=\pm1$, the radial component at the horizon differs from the Letelier value by less than $1\%$ with IC1 and by about $2\%$ with IC2, whereas the angular components differ by $18$--$26\%$ with IC1 and $6$--$14\%$ with IC2, mainly because the horizon is displaced and $\xi^{\hat\theta}_{\rm I}=\xi_b\,r/r_b$. The comparison on the shadow-blind line is made in Sec.~\ref{sec:fixedM}.

\section{Black holes on the shadow-blind line}
\label{sec:blind}

Equation~\eqref{eq:blind} defines black holes whose asymptotic capture scale agrees with the Letelier value through second order in the curvature couplings at fixed $M$ and $a$. The first difference is of third order, Eq.~\eqref{eq:cubic}, and is below $4\times10^{-5}$ for the two black holes of Table~\ref{tab:blind}. These examples follow the straight tangent line. The nearby curve $\sbp=3\kappa/2+\kappa^3/405+O(\kappa^4)$ yields $b_c=b_L$ exactly (Sec.~\ref{sec:blindline}). Here we compare them with Letelier through the tidal tensor and the Jacobi fields, first at fixed mass and then at fixed horizon radius, and through their optical appearance.

The examples use $a=0.1$, which is outside the range suggested by the precession of S2 for these couplings if the cloud extends to its orbit (Sec.~\ref{sec:precession}). Since $\widetilde A$ and $F/(1-a)$ in units of $\Md$ depend only on $(\kappa,\sbp)$, the same black holes exist for smaller $a$, with the same shadow ratio, the same radii in units of $\Md$ and the same ratios of the tidal components at the respective horizons. For $a=10^{-4}$, Eq.~\eqref{eq:precession-p} gives $f_{\mathrm{SP}}\simeq1.09$, $1.06$ and $1.00$ for Letelier and the two black holes of Table~\ref{tab:blind}, all within the $2\sigma$ interval of Sec.~\ref{sec:precession}. Keeping $(\kappa,\sbp)$ fixed as $a$ decreases, however, requires large $\lambda_1$ (Sec.~\ref{sec:parameters}): $\lambda_1\simeq900\Md^2$ and $2700\Md^2$ for $a=10^{-4}$, whereas $\lambda_2=3\kappa\Md^2/2$ remains of order $\Md^2$. Inserting these values and the respective horizon radii into the Ricci scalar in Eq.~\eqref{eq:ricci-invariants} gives $\lambda_1 R(r_+)\simeq53$ and $379$. The solutions remain exact within the action~\eqref{eq:action} taken as a classical model. If the action is interpreted as the leading part of a worldsheet curvature expansion, the large value of this operator precludes treating it as a small correction to the Nambu--Goto term without a separate justification of the truncation. An orbital fit in the conical geometry would still be needed to establish an observational bound. The energy conditions also have to be reassessed when $a$ is changed at fixed $(\kappa,\sbp)$. In particular, the null-energy statements for the negative-coupling examples in Sec.~\ref{sec:disk} refer to $a=0.1$.

\subsection{Fixed mass}
\label{sec:fixedM}

On the line~\eqref{eq:blind}, where $a\lambda_1=(1-a)s/3$, Eq.~\eqref{eq:tidal-linear} gives for infall from rest at infinity
\begin{align}
 \Er&=-\frac{2M}{r^3}\left[1-\frac{(1-a)s}{Mr}+\frac{3s}{r^2}\right], \label{eq:tidal-blind}\\
 \Et&=\frac{M}{r^3}\left[1-\frac{2(1-a)s}{3Mr}-\frac{3s}{r^2}\right].
\end{align}
The tidal field is modified at first order. For $s>0$ the angular compression is reduced at every radius within this approximation. The first-order correction to the radial stretching vanishes at $r=3M/(1-a)$; the stretching is weaker than in Letelier outside this radius and stronger inside it.

\begin{figure}
\includegraphics[width=\columnwidth]{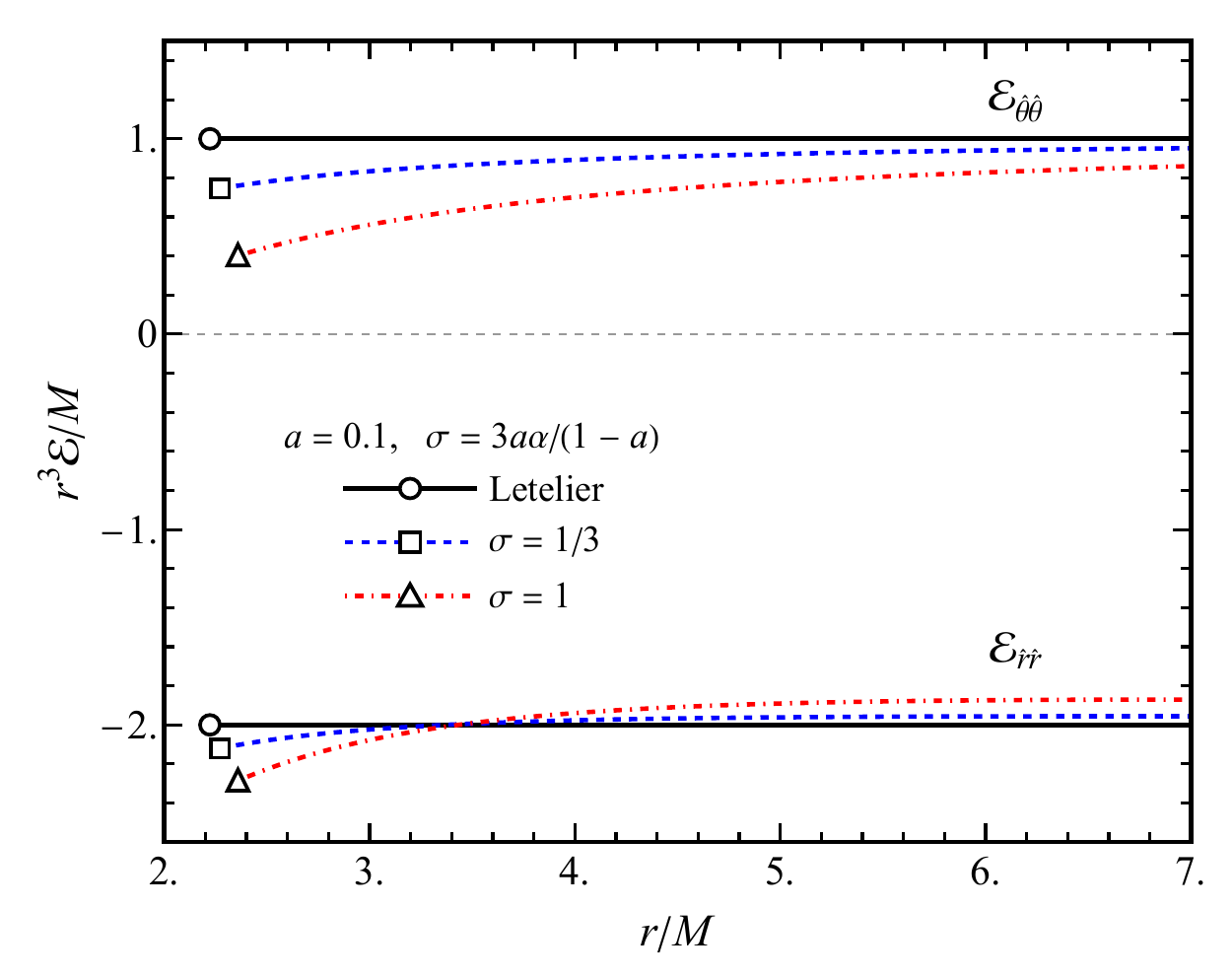}
\caption{Tidal components $r^3\mathcal{E}/M$ for infall from rest at infinity, from Eq.~\eqref{eq:tidal-algebraic} with the full metric, for Letelier (solid) and for two black holes on the shadow-blind line~\eqref{eq:blind} with $\sigma=1/3$ (dashed) and $\sigma=1$ (dot-dashed), all with $a=0.1$. The upper curves show the angular component $\mathcal{E}_{\hat\theta\hat\theta}$ and the lower curves the radial component $\mathcal{E}_{\hat r\hat r}$. Open symbols mark the horizon values. The asymptotic capture scales differ from the Letelier value by less than $4\times10^{-5}$.}
\label{fig:tidal}
\end{figure}

Table~\ref{tab:blind} and Fig.~\ref{fig:tidal} show the comparison for the full metric. For $\sigma=1/3$ the angular tidal component is $30\%$ smaller than in Letelier at the horizon and still $6\%$ smaller at $r=6M$, whereas the radial component changes by less than $3\%$ at the radii listed. Figure~\ref{fig:tidal} shows that these trends hold throughout the exterior: the angular component remains below the Letelier value at every radius and approaches it at large $r$, while the radial curves cross the Letelier one at $r\simeq 3.37M$ and $3.43M$ for $\sigma=1/3$ and $1$, close to the first-order value $3M/(1-a)\simeq 3.33M$ obtained from \eqref{eq:tidal-blind}; the radial stretching is stronger than in Letelier inside this radius and weaker outside it. The local tidal tensor therefore distinguishes these configurations at fixed $M$ and $a$, primarily through the angular components.

\begin{figure}
\includegraphics[width=\columnwidth]{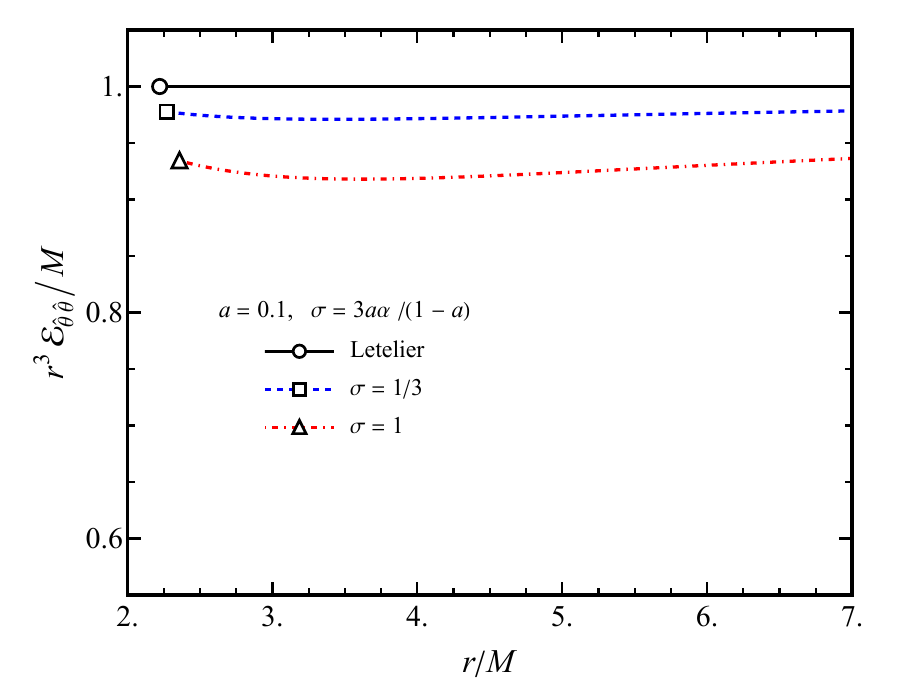}
\caption{Angular tidal component $r^3\Et^{(\mathrm{st})}/M$ for static observers, Eq.~\eqref{eq:static-angular}, for Letelier (solid) and for the black holes of Fig.~\ref{fig:tidal} with $\sigma=1/3$ (dashed) and $\sigma=1$ (dot-dashed), all with $a=0.1$. Open symbols mark the horizon limits. The corresponding curves for infall from rest at infinity are the angular curves of Fig.~\ref{fig:tidal}, and the radial component is the same for both observers.}
\label{fig:static-infall}
\end{figure}

This distinction depends on the observer. Static observers measure the same radial component, but their angular component, Eq.~\eqref{eq:static-angular}, stays close to the Letelier value (Fig.~\ref{fig:static-infall}; for infall, see the angular curves of Fig.~\ref{fig:tidal}): in the exterior limit $r\to r_+^+$ it is $8\%$ and $22\%$ below it for $\sigma=1/3$ and $1$, against $30\%$ and $66\%$ for infall from rest at infinity (Table~\ref{tab:blind}). Most of the reduction therefore comes from the energy-dependent term in Eq.~\eqref{eq:static-vs-infall}.

\begin{figure}
\includegraphics[width=\columnwidth]{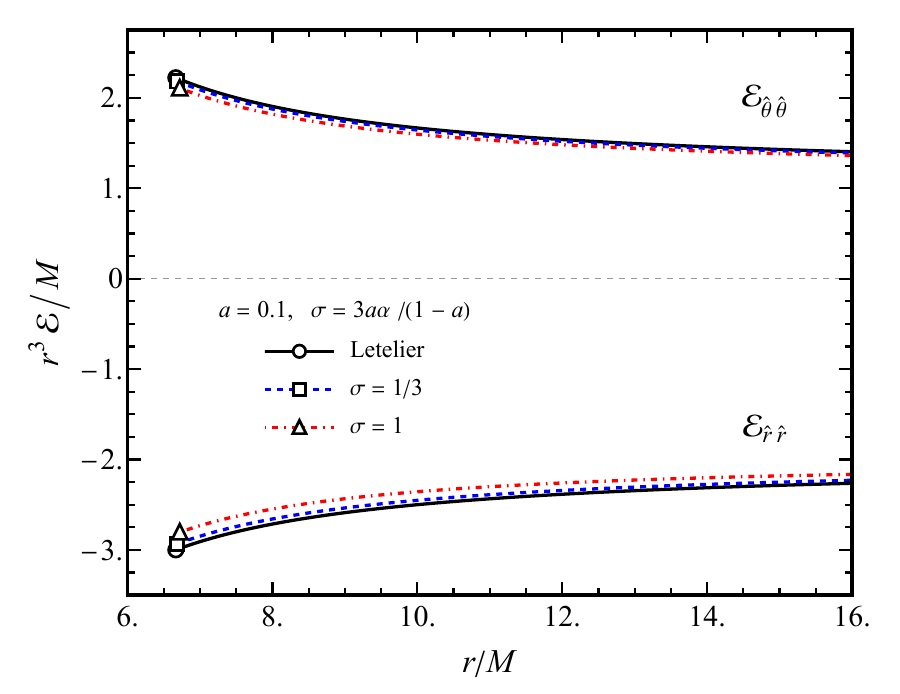}
\caption{Tidal components $r^3\mathcal{E}/M$ for circular geodesic observers, Eq.~\eqref{eq:tidal-circular}, for Letelier (solid) and for the black holes of Fig.~\ref{fig:tidal} with $\sigma=1/3$ (dashed) and $\sigma=1$ (dot-dashed), all with $a=0.1$. The curves start at the respective ISCO, marked by open symbols. The upper curves show the angular component $\mathcal E^{(\mathrm{c})}_{\hat\theta\hat\theta}$ and the lower curves the radial component $\mathcal E^{(\mathrm{c})}_{\hat r\hat r}$.}
\label{fig:circular}
\end{figure}

Observers on stable circular orbits, confined to $r\geq r_{\rm ISCO}$, see an even smaller effect (Fig.~\ref{fig:circular}). At the respective ISCO the components of Eq.~\eqref{eq:tidal-circular} are $2.5$--$9\%$ below the Letelier values (Table~\ref{tab:blind}), and the differences decrease outward, since $N$ approaches unity. Both the radial stretching and the angular compression are weaker than in Letelier at every radius shown. These differences are nevertheless larger than the displacement of the ISCO itself, which moves outward by $0.26\%$ and $0.82\%$ (Sec.~\ref{sec:kepler}), so for circular orbits the tidal field is more sensitive to the couplings than the radius of the ISCO.

\begin{table}
\caption{Black holes on the shadow-blind line~\eqref{eq:blind} compared with Letelier at the same $M$ and $a=0.1$. Tidal entries are ratios to the Letelier value, taken at the respective horizons, photon spheres and ISCOs and at the same areal radius $6M$. The rows $\Et$ refer to infall from rest at infinity, the rows $\Et^{(\mathrm{st})}$ to static observers, Eq.~\eqref{eq:static-angular}, whose value at $r_+$ is the horizon limit, and the rows $\mathcal E^{(\mathrm{c})}$ to circular geodesic observers, Eq.~\eqref{eq:tidal-circular}; the rows $\Er$ hold for both infalling and static observers.}
\label{tab:blind}
\begin{ruledtabular}
\begin{tabular}{lccc}
 & Letelier & $\sigma=1/3$ & $\sigma=1$\\
$\alpha$              & 0      & 1                  & 3\\
$r_+/M$               & 2.2222 & 2.2706             & 2.3588\\
$\rph/M$              & 3.3333 & 3.3662             & 3.4289\\
$b_c/b_L-1$           & 0      & $-1.5\times10^{-6}$ & $-3.8\times10^{-5}$\\
$\Er$ at $r_+$        & 1      & 0.994              & 0.956\\
$\Er$ at $\rph$       & 1      & 0.971              & 0.919\\
$\Er$ at $6M$         & 1      & 0.978              & 0.937\\
$\Et$ at $r_+$        & 1      & 0.699              & 0.336\\
$\Et$ at $\rph$       & 1      & 0.835              & 0.580\\
$\Et$ at $6M$         & 1      & 0.940              & 0.827\\
$\Et^{(\mathrm{st})}$ at $r_+$  & 1 & 0.917 & 0.781\\
$\Et^{(\mathrm{st})}$ at $\rph$ & 1 & 0.943 & 0.844\\
$\Et^{(\mathrm{st})}$ at $6M$   & 1 & 0.976 & 0.930\\
$\mathcal E^{(\mathrm{c})}_{\hat r\hat r}$ at $r_{\rm ISCO}$      & 1 & 0.970 & 0.912\\
$\mathcal E^{(\mathrm{c})}_{\hat\theta\hat\theta}$ at $r_{\rm ISCO}$ & 1 & 0.975 & 0.925\\
\end{tabular}
\end{ruledtabular}
\end{table}

\begin{figure*}
\includegraphics[width=\textwidth]{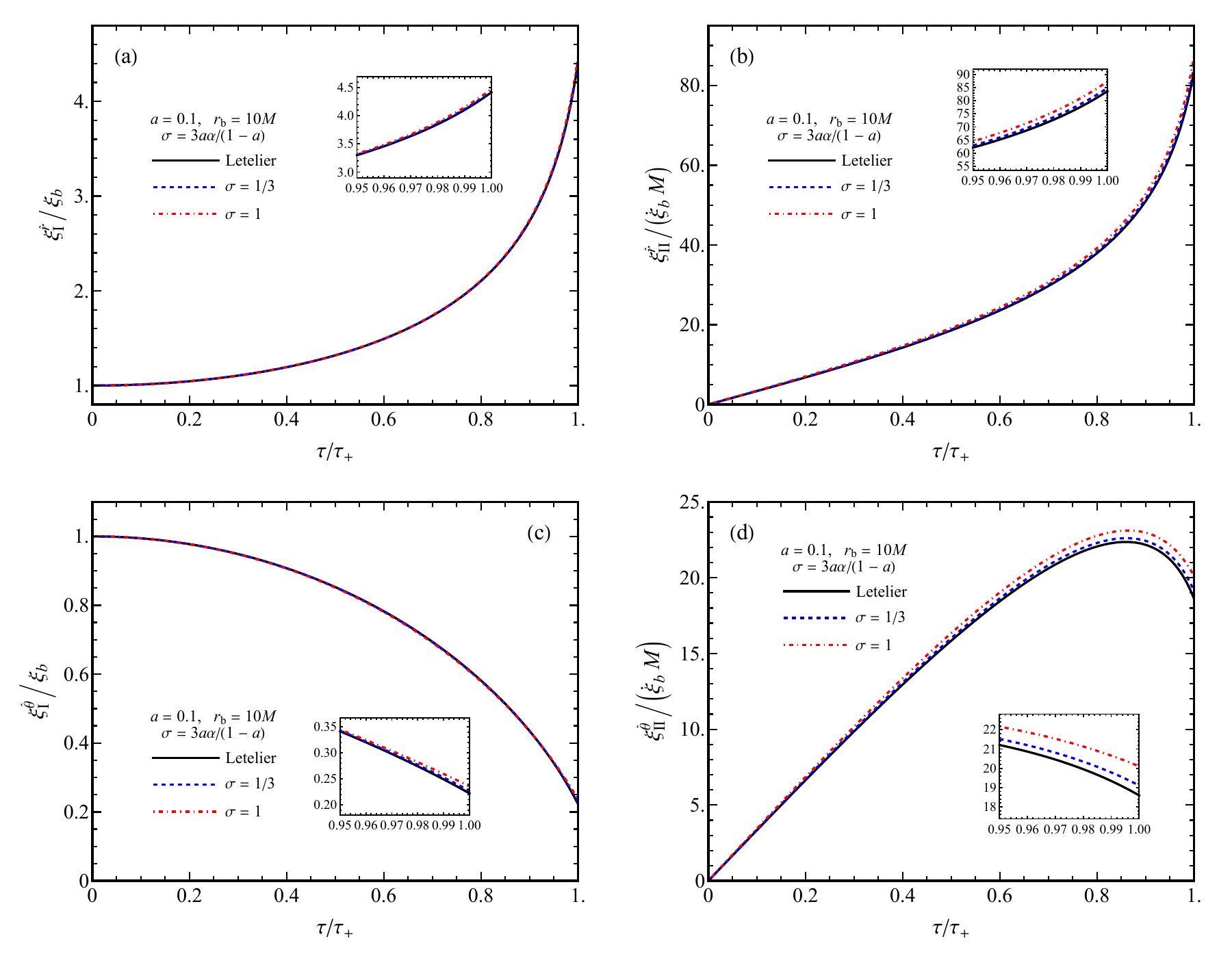}
\caption{Components of the deviation vector as functions of $\tau/\tau_+$, for radial infall from rest at $r_b=10M$ with $a=0.1$: radial component with initial data IC1 (a) and IC2 (b), and angular component with IC1 (c) and IC2 (d). Letelier black hole (solid) and black holes on the shadow-blind line with $\sigma=1/3$ (dashed) and $\sigma=1$ (dot-dashed). The ordinates are $\xi_{\mathrm I}^{\hat i}/\xi_b$ for IC1 and $\xi_{\mathrm{II}}^{\hat i}/(\dot\xi_b M)$ for IC2. The insets enlarge the interval $0.95\le\tau/\tau_+\le1$.}
\label{fig:jacobi}
\end{figure*}

The Jacobi fields qualify this comparison. The transverse separation of free particles released together is $r/r_b$ in both geometries (Eq.~\eqref{eq:jacobi}), so the change in $\Et$ is compensated by the change in the rate of infall. Figure~\ref{fig:jacobi} shows the radial (a), (b) and angular (c), (d) components of the deviation vector along the infall from $r_b=10M$, as functions of $\tau/\tau_+$. This normalization aligns the horizon endpoints and compares the separations at equal fractions of the proper time of fall. The absolute duration differs from the Letelier value (Table~\ref{tab:jacobi}), so equal values of $\tau/\tau_+$ generally correspond to different elapsed proper times.

The upper block of Table~\ref{tab:jacobi} shows a much smaller relative effect in the accumulated separation than in the tidal tensor: at the horizon the components of the deviation vector differ from the Letelier values by $0.4$--$8\%$, the angular ones mainly because the horizon is displaced.

\subsection{Fixed horizon radius}
\label{sec:fixedrh}

The fixed-mass comparison applies when the mass is independently determined, for instance from orbital dynamics. A comparison at fixed horizon radius is obtained by expressing the solutions in units of $r_+$; the relation~\eqref{eq:blind} between $s$ and $\lambda_1$ is unaffected. On that line Eq.~\eqref{eq:tidal-horizon} becomes, for $E^2=1-a$,
\begin{align}
 r_+^2\Er(r_+)&=-(1-a)\left[1+\frac{2}{3}x_+-\frac{4}{3}x_+^2\right],\\
 r_+^2\Et(r_+)&=\frac{1-a}{2}\left[1-\frac{2}{3}x_+-4x_+e^{-2x_+}\right],
 \label{eq:fixed-horizon}
\end{align}
with the Letelier values recovered at $x_+=0$. The two black holes of Table~\ref{tab:blind} have $x_+=0.0647$ and $0.1797$. In this normalization $b_c/r_+$ is $2$--$6\%$ smaller than in Letelier and the angular tidal component at the horizon $27$--$62\%$ smaller, whereas the magnitude of the radial one increases by $4$--$8\%$ (lower block of Table~\ref{tab:jacobi}). In either normalization the angular tidal component is the quantity most sensitive to the two-function structure of the background.

\begin{table}
\caption{Infall from rest for $a=0.1$ on the shadow-blind line~\eqref{eq:blind}: ratios to the Letelier values. Upper block: same mass, release at $r_b=10M$. Lower block: same horizon radius, release at $r_b=4.5r_+$, lengths in units of $r_+$. Deviation components and the proper time of fall $\tau_+$ are evaluated at the horizon. Tidal components are for $E^2=1-a$.}
\label{tab:jacobi}
\begin{ruledtabular}
\begin{tabular}{lcc}
 & $\sigma=1/3$ & $\sigma=1$\\
\multicolumn{3}{l}{Fixed $M$}\\
$\xi^{\hat r}_{\mathrm I}$   & 1.004 & 1.013\\
$\xi^{\hat r}_{\mathrm{II}}$ & 1.014 & 1.044\\
$\xi^{\hat\theta}_{\mathrm I}$ & 1.022 & 1.061\\
$\xi^{\hat\theta}_{\mathrm{II}}$ & 1.028 & 1.081\\
$\tau_+$                    & 1.011 & 1.032\\
\multicolumn{3}{l}{Fixed $r_+$}\\
$b_c$                       & 0.979 & 0.942\\
$\Er(r_+)$                  & 1.038 & 1.077\\
$\Et(r_+)$                  & 0.730 & 0.378\\
$\xi^{\hat r}_{\mathrm I}$   & 1.018 & 1.051\\
$\xi^{\hat r}_{\mathrm{II}}$ & 1.040 & 1.116\\
$\xi^{\hat\theta}_{\mathrm I}$ & 1.000 & 1.000\\
$\xi^{\hat\theta}_{\mathrm{II}}$ & 1.031 & 1.090\\
$\tau_+$                    & 1.023 & 1.067\\
\end{tabular}
\end{ruledtabular}
\end{table}

\subsection{Optical appearance}
\label{sec:disk}

The asymptotic capture scale depends only on $A$, while the trajectories also depend on the lapse (Sec.~\ref{sec:rays}). Agreement of $b_c$ through second order along Eq.~\eqref{eq:blind} therefore leaves open how closely the images agree. On this line, however, the two spacetimes are conformally related at first order in $s$. With the change of radial coordinate
\begin{equation}
 r=\rho+\frac{s}{3\rho},
 \label{eq:blind-map}
\end{equation}
where $\rho$ is the areal radius of the Letelier geometry, and the same $t$, Eq.~\eqref{eq:weak} with $a\lambda_1=(1-a)s/3$ gives, at first order in $s$,
\begin{equation}
 A=\Omega^2f_{\rm L}(\rho),\qquad F=\Omega^{-2}\left(\frac{dr}{d\rho}\right)^2f_{\rm L}(\rho),\qquad \Omega^2=\frac{r^2}{\rho^2},
 \label{eq:blind-AF}
\end{equation}
where $f_{\rm L}=1-a-2M/\rho$ is the Letelier metric function, so that
\begin{equation}
 ds^2=\left(1+\frac{2s}{3\rho^2}\right)ds_{\rm L}^2+O(s^2),
 \label{eq:conformal}
\end{equation}
where $ds_{\rm L}^2$ is the Letelier metric. Written in ingoing Eddington--Finkelstein coordinates, in which the Letelier metric is regular at the horizon, Eq.~\eqref{eq:conformal} holds across it. Off the line, $\Omega^2$ is fixed by the angular part, and the first-order corrections to $A$ and $F$ cannot both be matched by a choice of $r(\rho)$. Null geodesics are conformally invariant up to their affine parametrization, so the rays coincide at first order. Equivalently, the optical metrics $dr^2/(AF)+r^2d\Omega^2/A$, whose geodesics are the spatial paths of the rays, are isometric at this order, and a ray is labeled by $b$ and by the azimuth it sweeps, both invariant under the change of radial coordinate: if $u(\phi)$ solves Eq.~\eqref{eq:ray} for Letelier, $u-su^3/3$ solves it on the line with the same $\widetilde b$, at first order in $s$ and at each fixed $\widetilde b\neq\widetilde b_c$. Consequently, the observables determined solely by the spatial paths of the rays, labeled by $\widetilde b$, and by the azimuth they sweep agree with the Letelier values up to corrections of order $s^2$: the number of orbits $n(\widetilde b)$, the ranges of the lensing and photon rings, the exponent $\gamma$ and the inner shadow radius $\widetilde b_{\rm in}$, as well as $b_c$, for which the second-order correction also vanishes [Eq.~\eqref{eq:cubic}]. Quantities that depend on the conformal factor, such as the frequency shift, and those defined by timelike geodesics change already at first order. The transfer functions are only relabeled: at fixed $\widetilde b$, $r_m$ follows from $r_m^{\rm L}$ by Eq.~\eqref{eq:blind-map}. The event horizon and the photon sphere are displaced according to the same map, by $s/(3r_+)$ and $s/(3\rph)$, which reproduces the first-order displacements $(1-a)s/(6M)$ and $(1-a)s/(9M)$ quoted in Sec.~\ref{sec:blindline}. The ISCO is not determined by the optical metric, but at this order it also follows the map, moving by $s/(3r_{\rm ISCO})=(1-a)s/(18M)$.

For a static observer at a fixed finite areal radius $r_o$ outside both photon spheres, Eq.~\eqref{eq:shadow} and the first-order expansion of $A$ along the line yield
\begin{equation}
 \frac{\sin\vartheta_{\rm sh}(r_o)}{\sin\vartheta_{\rm sh}^{\rm L}(r_o)}
 =1+\frac{s}{3r_o^2}\frac{r_o-3\Md}{r_o-2\Md}+O(s^2) ,
 \label{eq:blind-finite-observer}
\end{equation}
at fixed $r_o/\Md$. The first-order correction comes from the local redshift factor at the observer. It vanishes in the distant-observer limit. If the observers are paired by Eq.~\eqref{eq:blind-map} instead, the ratio $A(r_o)/r_o^2$ agrees with the Letelier value through first order by Eq.~\eqref{eq:conformal}. The angular shadow then agrees through first order as well.

For distant observers, we checked the optical hierarchy with the full metric for the two black holes of Table~\ref{tab:blind}, using the procedure of Secs.~\ref{sec:rays} and \ref{sec:intensity}. Along the line, the change of the total azimuth at fixed $\widetilde b$ grows as $\sbp^2$ for $\sbp\leq0.04$ and $3\Md\leq\widetilde b\leq12\Md$ with $|\widetilde b-\widetilde b_c|\geq0.05\Md$; for $\sbp=0.01$ it is at most $2\times10^{-6}$ there, against $2\times10^{-4}$--$0.12$ on the axis $\kappa=0$, whereas the numerical error in the azimuth is below $10^{-9}$ in this range. Near $\widetilde b_c$ the expansion is not uniform, since the azimuth diverges logarithmically with the coefficient $\pi/\gamma$, but the change remains of order $\sbp^2$ at each fixed $\widetilde b\neq\widetilde b_c$. Table~\ref{tab:disk-blind} lists the ring ranges, $\gamma$ and $\widetilde b_{\rm in}$. For $\sigma=1/3$ the ring boundaries and $\widetilde b_{\rm in}$ differ from the Letelier values by at most $5\times10^{-4}\Md$ and $\gamma$ by $0.02\%$, and for $\sigma=1$, whose $\sbp$ is three times larger, the deviations of the ring widths, $\gamma$ and $\widetilde b_{\rm in}$ are close to nine times larger, as expected for a second-order effect. The direct transfer functions follow the relabeling above to $7\times10^{-4}\Md$ for $\sigma=1/3$ and $6\times10^{-3}\Md$ for $\sigma=1$ at $3\Md\leq\widetilde b\leq12\Md$.

\begin{figure*}
\centering
\includegraphics[width=\textwidth]{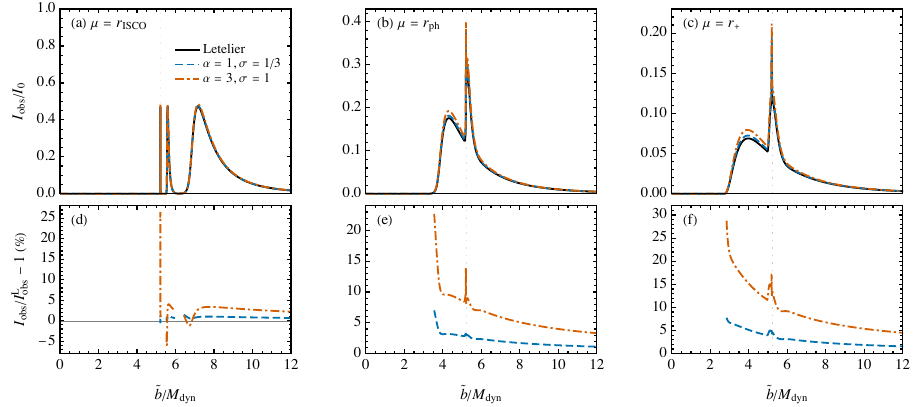}
\caption{Observed intensity summed through the third crossing (top) and its percentage difference from the Letelier value at the same $\widetilde b$ (bottom) for a thin disk viewed face-on, Eqs.~\eqref{eq:Iobs} and \eqref{eq:profiles}, with the profile centered at the ISCO (a), (d), at the photon sphere (b), (e) and at the event horizon (c), (f), for Letelier (black, solid) and for the black holes of Table~\ref{tab:blind}, $\alpha=1$, $\sigma=1/3$ (blue, dashed) and $\alpha=3$, $\sigma=1$ (red, dash-dotted), all with $a=0.1$. The percentage difference is shown where the three-crossing Letelier intensity exceeds $1\%$ of its maximum. The vertical dotted line marks $\widetilde b_c$, common to the three black holes to better than $4\times10^{-5}$. Lengths in units of $\Md$.}
\label{fig:disk-blind}
\end{figure*}

The observed intensity depends on the conformal factor through the redshift. By Eq.~\eqref{eq:blind-AF}, $\widetilde A=\Omega^2\widetilde A_{\rm L}$, and at first order
\begin{equation}
 \widetilde A^2(r_m)=\widetilde A_{\rm L}^2(r_m^{\rm L})\left[1+\frac{4s}{3r_m^2}+O(s^2)\right].
 \label{eq:blind-redshift}
\end{equation}
For $s>0$ light emitted at the image of a given Letelier radius therefore reaches the observer less redshifted. Since $r_{\rm ISCO}$, $\rph$ and $r_+$ follow Eq.~\eqref{eq:blind-map}, the centers of the profiles~\eqref{eq:profiles} are carried along by the same map, $\mu=\mu_{\rm L}+s/(3\mu_{\rm L})$, but their width $\varsigma$ is fixed in areal radius, so the map also distorts them. With Eq.~\eqref{eq:Iobs}, the contribution $I_m=\widetilde A^2(r_m)I_{\rm em}(r_m)$ of the $m$th crossing at fixed $\widetilde b$ is, at first order,
\begin{equation}
 \frac{I_m}{I_m^{\rm L}}=1+\frac{4s}{3\rho_m^2}+\frac s3\left(\frac1{\rho_m}-\frac1{\mu_{\rm L}}\right)\frac{I_{\rm em}^{\rm L\prime}(\rho_m)}{I_{\rm em}^{\rm L}(\rho_m)}+O(s^2),
 \label{eq:blind-intensity}
\end{equation}
where $\rho_m=r_m^{\rm L}(\widetilde b)$, $I_{\rm em}^{\rm L}$ is the Letelier profile and the prime denotes $d/d\rho$. The expansion applies where $I_m^{\rm L}\neq0$ and the $m$th crossing exists in both geometries, away from the values of $\widetilde b$ at which the number of crossings changes and from $\widetilde b_c$, where it is not uniform. The second term is the redshift~\eqref{eq:blind-redshift} and the third the distortion of the profile. The distortion vanishes at the maximum of the emission profile, which in general does not coincide with that of $I_{\rm obs}$, and there the redshift gives the whole excess; elsewhere it grows with the logarithmic slope of the profile. For the direct emission and $\sigma=1/3$, where the Letelier contribution exceeds $10\%$ of its maximum, Eq.~\eqref{eq:blind-intensity} reproduces the ray-traced ratio $I_1/I_1^{\rm L}$ to $0.15\%$ and $0.4\%$ for the profiles centered at the photon sphere and at the horizon, against $1.1\%$ and $1.9\%$ with the redshift term alone; for the profile centered at the ISCO the residual, at most $0.6\%$, grows by a factor of about nine from $\sigma=1/3$ to $\sigma=1$ and is therefore of second order. Figure~\ref{fig:disk-blind} shows the three-crossing observed intensity and its percentage difference from Letelier at the same $\widetilde b$. The excess is about $4s/(3r^2)$ at the radius where the emission profile peaks, close to $1\%$ and $3\%$ for $\sigma=1/3$ and $1$ with the profile centered at the ISCO and $3\%$ and $9\%$ with the one at the photon sphere, and it grows towards the inner shadow, where the direct rays come from the vicinity of the horizon. The rings appear at nearly the same $\widetilde b$ in the three cases, displaced only at second order (Table~\ref{tab:disk-blind}), and the features of the ratio near $\widetilde b_c$ come from the narrow ring peaks, where small changes in height and position give large ratios. The maxima and integrated fluxes of the three-crossing images increase more for emission concentrated at smaller radii (Table~\ref{tab:disk-blind}), whereas the fraction of the flux in the second crossings changes by at most $0.3$ percentage points.

The images obtained as in Fig.~\ref{fig:images} differ from the Letelier ones mainly in brightness. Normalized to its own maximum, the three-crossing profile $I_{\rm obs}^{(\leq3)}(\widetilde b)$ differs from the Letelier one by at most $0.6\%$ of the maximum for $\sigma=1/3$ and $5\%$ for $\sigma=1$, the latter at the lensing ring for the profile centered at the ISCO. Part of the brightness difference can be absorbed into the normalization $I_0$ of the emission, but these residual differences in the normalized radial intensity cannot.  Along the line~\eqref{eq:blind} the observables therefore have a hierarchy of sensitivity to the couplings: the asymptotic capture scale changes at third order; the ring ranges, $\gamma$, $\widetilde b_{\rm in}$ and, away from $\widetilde b_c$, the azimuth at second order; and the redshift, the resolved intensity away from critical rays, the fixed-$r_o$ angular shadow, the areal radii, the ISCO, the precession (Sec.~\ref{sec:precession}) and the tides at first order. Whether thin-disk images can separate these black holes from Letelier thus depends on how well the emission is known and on the angular resolution. The angular tidal component, which differs by $30\%$ and $66\%$ at the horizon for infall from rest (Table~\ref{tab:blind}), is much more sensitive.

Equation~\eqref{eq:conformal} holds for either sign of $s$, and the same hierarchy is found on the half of the line with $\lambda_1<0$ and $s<0$. For the black hole with $\alpha=-1$ and $\sigma=-1/3$, the mirror image of the case $\sigma=1/3$, the ring boundaries and $\widetilde b_{\rm in}$ agree with those of $\sigma=1/3$ to $3\times10^{-5}\Md$ and $\gamma$ to $10^{-6}$, whereas the first-order effects change sign: $b_c/b_L-1=+1.7\times10^{-6}$, the maxima of $I_{\rm obs}$ are $1$--$5\%$ below the Letelier values and the angular tidal component at the horizon is $44\%$ above it. For $a=0.1$ this black hole satisfies the null and weak energy conditions in the whole exterior, and for $\sbp=-0.2$ the dominant condition also holds (Sec.~\ref{sec:energy}), with $b_c/b_L-1=+6.7\times10^{-7}$ and an angular tidal component at the horizon $31\%$ above the Letelier value. The degeneracy of the shadow and of the trajectories of light therefore does not depend on the violation of the null energy condition.

\begin{table}
\caption{Optical quantities for the black holes of Table~\ref{tab:blind} ($a=0.1$), with the conventions of Table~\ref{tab:rings} and Sec.~\ref{sec:intensity}. Lengths in units of $\Md$. The peak intensities and the fluxes integrated up to $\widetilde b=120\Md$ use the first three crossings and are divided by the corresponding Letelier values. The last block gives the fraction of this flux in the second crossing. The profiles are centered at the ISCO, the photon sphere or the event horizon.}
\label{tab:disk-blind}
\begin{ruledtabular}
\begin{tabular}{lccc}
 & Letelier & $\sigma=1/3$ & $\sigma=1$\\
\multicolumn{4}{l}{Range of $\widetilde b$ with $n>3/4$}\\
lower end & 4.9691 & 4.9689 & 4.9672\\
upper end & 6.5413 & 6.5414 & 6.5419\\
\multicolumn{4}{l}{Range of $\widetilde b$ with $n>5/4$}\\
lower end & 5.1837 & 5.1837 & 5.1833\\
upper end & 5.2441 & 5.2441 & 5.2441\\
$\gamma$ & $2.9804$ & $2.9798$ & $2.9751$\\
$\widetilde b_{\rm in}$ & $2.7271$ & $2.7267$ & $2.7232$\\
\multicolumn{4}{l}{$\max I_{\rm obs}$, ratio}\\
ISCO & 1 & 1.009 & 1.028\\
Photon sphere & 1 & 1.031 & 1.093\\
Horizon & 1 & 1.049 & 1.145\\
\multicolumn{4}{l}{Total flux, ratio}\\
ISCO & 1 & 1.009 & 1.027\\
Photon sphere & 1 & 1.023 & 1.070\\
Horizon & 1 & 1.033 & 1.098\\
\multicolumn{4}{l}{Second crossings (\%)}\\
ISCO & 4.29 & 4.29 & 4.29\\
Photon sphere & 9.05 & 9.09 & 9.17\\
Horizon & 9.54 & 9.64 & 9.84\\
\end{tabular}
\end{ruledtabular}
\end{table}

\section{Conclusions}
\label{sec:conclusions}

We have studied black holes supported by a cloud of strings with nonminimal worldsheet couplings to the curvature. The background has two metric functions, $A=N^2F$ with $N=e^{s/r^2}$, and its field equations make the photon-sphere condition, the critical impact parameter, the curvature invariants and the tidal tensor measured by radially infalling, static and circular observers algebraic in $F$. The center is a curvature singularity for every $a>0$; when $s$ or $\lambda_1$ is nonzero the quadratic invariants diverge faster than in the Letelier geometry, as a power of $1/r$ for $s\geq0$ and generically exponentially for $s<0$, while $\lambda_3$ does not enter the metric.

At fixed mass, positive $\sigma$ enlarges the horizon, the photon sphere and the asymptotic capture scale, while positive $\alpha$ reduces them. The two effects compensate along the shadow-blind line $\lambda_2=3a\lambda_1/(1-a)$, where the critical impact parameter agrees with the Letelier value through second order. Along this line the two spacetimes are conformally related at first order, Eq.~\eqref{eq:conformal}, so the trajectories of light coincide at that order. The degeneracy is lifted hierarchically: the redshift, the thin-disk intensity away from critical rays, the areal radii, the precession and the tidal tensor change at first order, the ring widths, the angular Lyapunov exponent and the inner shadow at second order, and the critical impact parameter at third order, while a static angular measurement at a fixed finite areal radius changes at first order. The conformal argument applies to any two static metrics related at first order by a conformal factor and a radial reparametrization that reduce to the identity at infinity, whereas the vanishing of the second-order correction to $b_c$ is a property of the present line. For $a=0.1$ and the adopted emission profiles, the maxima of the three-crossing images change by up to $15\%$ and the intensity normalized to its maximum by up to $5\%$, while the critical impact parameter changes by less than $4\times10^{-5}$. The same hierarchy holds on the half of the line with $s<0$, which contains configurations that satisfy the null energy condition, and for every $a$, although the azimuth, the intensity, the precession and the energy-condition classification depend on $a$. Keeping $\kappa$ and $\sbp$ fixed at an $a$ compatible with the S2 estimate requires large $\lambda_1$, for which the effective-action interpretation is uncontrolled in the positive-coupling examples.

Among the first-order observables, the angular tidal component near the horizon separates these black holes most clearly. For $\sigma=1/3$ it is $30\%$ below the Letelier value at the horizon for infall from rest, while the radial component changes by less than $3\%$. The difference depends on the observer, reaching $8\%$ for static observers in the near-horizon limit and a few percent for circular observers outside the ISCO, so the tidal signature of the lapse is a near-horizon effect, strongest in free fall. It is a geometric distinction between the spacetimes, which does not by itself imply that the difference is measurable with present instruments. The Jacobi fields, which reduce to quadratures, show that the accumulated separation of free particles differs from Letelier only at the percent level. At fixed horizon radius, instead of fixed mass, the critical impact parameter differs from the Letelier value by $2$--$6\%$.

The radial tidal component is the same for every radially moving observer, whereas the angular ones contain the term $-2sF\gamma^2v^2/r^4$ of Eq.~\eqref{eq:static-vs-infall}, which vanishes for single-function metrics. For static observers the transverse compression holds throughout the exterior in the range examined. For $\lambda_1=0$ radial stretching turns into compression outside the horizon for $-4/\pi<\sbp\lesssim-0.9355$, for infalling and static bodies alike, while the angular component at the horizon remains compressive for observers released from rest. For $\lambda_1\neq0$ the inversion occurs in a band of the $(\kappa,\sbp)$ plane adjacent to the curve of degenerate horizons for $\kappa>0$ and to the curve on which the horizon reaches the center for $\kappa<0$. It lies inside the photon sphere and is therefore not seen by circular observers, for whom the radial component at the ISCO is $-3$ times the static angular one in every metric of the form~\eqref{eq:metric}. For $\kappa\geq0$ the band lies outside the $1\sigma$ interval of Sgr A* except for $\kappa\lesssim0.03$, whereas for $-1\leq\kappa\leq-0.25$ it lies inside the $2\sigma$ one.

With the dynamical mass $M/(1-a)$ and the areal distance, the normalized shadow size depends only on $\kappa$ and $\sbp$ and equals $3\sqrt3$ for every Letelier black hole. The intervals adopted for Sgr A* select a band around $\sbp=3\kappa/2$, with $\sbp\lesssim0.68$ at $\kappa=0$ and $\kappa\lesssim0.88$ at $\sbp=0$ at $2\sigma$. The solid angle deficit adds about $\pi a$ to the pericenter advance per revolution, and if the cloud extends to the orbit of S2 its precession gives $a\lesssim2\times10^{-4}$ for $\kappa=0$; at first relativistic order it depends on the couplings only through $\kappa$. The two observables constrain different combinations but leave one undetermined, which illustrates the limits of reconstructing a black hole geometry from a single observable and the need to combine null geodesics, timelike geodesics and local curvature.

The analysis concerns test photons and neutral test bodies. In the metric $g_{\mu\nu}$ all the energy conditions fail for $s>0$, which contains the half of the shadow-blind line with $\lambda_1>0$, while for $s<0$ and $\lambda_1\geq0$ only the dominant one can fail, for $\kappa<0.829$ when $a=0.1$. Apart from the Letelier point, no black hole on the shadow-blind line satisfies all of them in the whole exterior. Stability under perturbations of the strings, rotating configurations and the quasinormal spectrum remain open.

\begin{acknowledgments}
RNCF acknowledges financial support from the Brazilian agency CNPq through Grant No.~309908/2022-1. GA and MSO would like to thank Conselho Nacional de Desenvolvimento Científico e Tecnológico (CNPq) and Fundação Cearense de Apoio ao Desenvolvimento Científico e Tecnológico (FUNCAP) for financial support.
FSNL acknowledges funding from the Funda\c{c}\~{a}o para a Ci\^{e}ncia e a Tecnologia (FCT) through national funds under the research grant UID/04434/2025 (DOI 10.54499/UID/04434/2025).
\end{acknowledgments}

\appendix

\section{Weak-coupling expansions}
\label{app:weak}

Expanding Eq.~\eqref{eq:integral} at fixed $M$ gives
\begin{align}
 A(r)&=1-a-\frac{2M}{r}+\frac{2a\lambda_1}{r^2}\nonumber\\
 &\quad-s\left(\frac{2M}{r^3}-\frac{8a\lambda_1}{3r^4}\right)+O(s^2), \label{eq:weak}\\
 F(r)&=1-a-\frac{2M}{r}+\frac{2a\lambda_1}{r^2}\nonumber\\
 &\quad-s\left(\frac{2(1-a)}{r^2}-\frac{2M}{r^3}+\frac{4a\lambda_1}{3r^4}\right)+O(s^2).
\end{align}
Let $q\equiv2a\lambda_1$, of either sign, and let $r_+^{(0)}$, $r_0\equiv r_{\mathrm{ph}}^{(0)}$ and $b_0$ denote the outer horizon, photon sphere and critical impact parameter at $s=0$. To first order in $s$,
\begin{align}
 r_+&=r_+^{(0)}+s\frac{(1-a)(r_+^{(0)})^2-q/3}{r_+^{(0)}[(1-a)(r_+^{(0)})^2-q]},\\
 \rph&=r_0+s\frac{5Mr_0-4q}{r_0(3Mr_0-4q)},\\
 b_c&=b_0\left[1+s\frac{3Mr_0-2q}{r_0^2[(1-a)r_0^2-q]}\right].
 \label{eq:weak-orbits}
\end{align}
The denominator of the horizon shift vanishes at the extremal radius~\eqref{eq:extremal_radius}, so the expansion is not uniform near extremality. For $q=0$ these expressions reduce to Eq.~\eqref{eq:weak-letelier}, and to linear order in both couplings they give Eq.~\eqref{eq:linear-shadow}. Table~\ref{tab:optics} compares them with the full metric.

\begin{table}
\caption{Outer horizon, photon sphere and critical impact parameter from the full metric, in units of $M$, compared with the first-order value $b_c^{(1)}$ of Eq.~\eqref{eq:weak-orbits}.}
\label{tab:optics}
\setlength{\tabcolsep}{3.5pt}
\begin{ruledtabular}
\begin{tabular}{rrrrrrr}
$a$ & $\alpha$ & $\sigma$ & $r_+$ & $\rph$ & $b_c$ & $b_c^{(1)}$\\
0.1 & 0 & $-1.0$ & 1.6510 & 2.7447 & 5.4634 & 5.5381\\
0.1 & 0 & $-0.5$ & 1.9742 & 3.0648 & 5.7958 & 5.8119\\
0.1 & 0 & $0$    & 2.2222 & 3.3333 & 6.0858 & 6.0858\\
0.1 & 0 & $+0.5$ & 2.4309 & 3.5690 & 6.3467 & 6.3597\\
0.1 & 0 & $+1.0$ & 2.6143 & 3.7813 & 6.5858 & 6.6335\\
0.1 & 2 & $-1.0$ & 1.1166 & 2.2586 & 4.8955 & 5.0442\\
0.1 & 2 & $-0.5$ & 1.6848 & 2.7099 & 5.3386 & 5.3674\\
0.1 & 2 & $0$    & 2.0000 & 3.0410 & 5.6906 & 5.6906\\
0.1 & 2 & $+0.5$ & 2.2440 & 3.3151 & 5.9928 & 6.0138\\
0.1 & 2 & $+1.0$ & 2.4501 & 3.5541 & 6.2623 & 6.3370\\
0.3 & 0 & $-1.0$ & 2.4617 & 3.8607 & 8.3538 & 8.3892\\
0.3 & 0 & $-0.5$ & 2.6722 & 4.0830 & 8.6225 & 8.6307\\
0.3 & 0 & $0$    & 2.8571 & 4.2857 & 8.8723 & 8.8723\\
0.3 & 0 & $+0.5$ & 3.0240 & 4.4731 & 9.1066 & 9.1138\\
0.3 & 0 & $+1.0$ & 3.1772 & 4.6482 & 9.3281 & 9.3553\\
\end{tabular}
\end{ruledtabular}
\end{table}

Along the line~\eqref{eq:blind} we work in units of $\Md$, with $x=r/\Md$ and $z=\sbp$, so that $\kappa=2z/3$. Writing $F/(1-a)=\sum_nz^nf_n(x)$, Eq.~\eqref{eq:background_equations} gives $(xf_n)'=2f_{n-1}/x^2-(2/3)\delta_{n1}/x^2$ with $f_0=1-2/x$, and the mass is kept fixed by requiring $xf_n\to0$ at infinity for $n\geq1$. Then $f_1=-4/(3x^2)+2/x^3$, $f_2=8/(9x^4)-1/x^5$ and $f_3=-16/(45x^6)+1/(3x^7)$, and $\widetilde A=e^{2z/x^2}F/(1-a)$ is
\begin{align}
 \widetilde A={}&1-\frac2x+z\left(\frac{2}{3x^2}-\frac{2}{x^3}\right)+z^2\left(\frac{2}{9x^4}-\frac{1}{x^5}\right)\nonumber\\
 &+z^3\left(\frac{4}{45x^6}-\frac{1}{3x^7}\right)+O(z^4).
 \label{eq:A-blind}
\end{align}
The critical impact parameter follows from $(\widetilde b_c/\Md)^{-2}=\max_{x>x_+}V(x)$, where $x_+=r_+/\Md$ and $V\equiv\widetilde A/x^2=V_0+zV_1+z^2V_2+z^3V_3$. Since $V_1(3)=0$, the first-order term vanishes. At first order the maximum moves to $x_{\rm ph}=3+c_1z$, with $c_1=-V_1'(3)/V_0''(3)=1/9$, since $V_1'(3)=2/729$ and $V_0''(3)=-2/81$; the term $z/9$ is the displacement $s/(3\rph)$ of Sec.~\ref{sec:disk}. At second order $x_{\rm ph}=3+z/9-z^2/162+O(z^3)$. At second order the value of $V_2$ at the Letelier photon sphere, $V_2(3)=-1/6561$, is cancelled by the shift of the maximum, which contributes $V_1'(3)^2/[2|V_0''(3)|]=1/6561$. At third order the terms that contain the second-order shift of $x_{\rm ph}$ cancel because $V$ is stationary there, and
\begin{equation}
 V_3(3)+c_1V_2'(3)+\frac{c_1^2}{2}V_1''(3)+\frac{c_1^3}{6}V_0'''(3)=\frac{16}{2657205},
\end{equation}
the four terms being $-1/295245$, $1/19683$, $-10/177147$ and $8/531441$. Hence $\widetilde b_c^2=27-16\sbp^3/3645+O(\sbp^4)$ in units of $\Md^2$, i.e., $b_c/b_L=1-8\sbp^3/98415+O(\sbp^4)$, which is Eq.~\eqref{eq:cubic} with $\sbp=(1-a)^2\sigma$. Without the condition~\eqref{eq:blind} the first-order term is $1-\kappa/6+\sbp/9$, Eq.~\eqref{eq:linear-shadow}.

The angular Lyapunov exponent gives an independent measure of the curvature of the optical potential at its maximum. In the dimensionless variables used here Eq.~\eqref{eq:lyapunov} reads
\begin{equation}
 \frac{\gamma^2}{\pi^2(1-a)}
 =-\frac{x_{\rm ph}^4}{2}e^{-2z/x_{\rm ph}^2}
   V''(x_{\rm ph}),
 \label{eq:lyapunov-series-exact}
\end{equation}
where the derivative is with respect to $x$. Substituting Eq.~\eqref{eq:A-blind} and $x_{\rm ph}=3+z/9-z^2/162+O(z^3)$ gives
\begin{equation}
 \frac{\gamma}{\pi\sqrt{1-a}}=1-\frac{2z^2}{729}+O(z^3).
 \label{eq:lyapunov-blind-series}
\end{equation}
The optical-potential height therefore has a higher-order degeneracy than the angular instability. The series gives the leading quadratic shifts in $\gamma$ seen in Table~\ref{tab:disk-blind}.

\bibliographystyle{apsrev4-2}
\bibliography{ref}
\end{document}